\pdfoutput=1
\documentclass[10pt,twocolumn]{article}
\usepackage[paperwidth=607.408bp,paperheight=800.901bp,
  left=51bp,right=51bp,top=54bp,bottom=48bp,columnsep=24bp]{geometry}
\usepackage{times}
\usepackage[numbers,sort&compress]{natbib}
\usepackage[utf8]{inputenc}
\usepackage[T1]{fontenc}
\usepackage{hyperref}
\usepackage{url}
\usepackage{booktabs}
\usepackage{amsfonts}
\usepackage{microtype}

\usepackage{amsthm}
\usepackage[parfill]{parskip}
\usepackage{physics}
\usepackage{graphicx}
\usepackage{bm}
\usepackage{amssymb}
\usepackage{mathtools}
\usepackage{mathrsfs}
\usepackage{siunitx}
\usepackage{tikz, tikz-cd}

\DeclareMathOperator*{\argmin}{arg\,min}

\newcommand{\I}{\text{i}}

\definecolor{myblue}{cmyk}{1.,.7,0,.3}
\definecolor{myorange}{cmyk}{0,.6,1.,0}

\DeclareFontFamily{U}{wncy}{}
\DeclareFontShape{U}{wncy}{m}{n}{<->wncyr10}{}
\DeclareSymbolFont{mcy}{U}{wncy}{m}{n}
\DeclareMathSymbol{\Sh}{\mathord}{mcy}{"58}

\usepackage{multirow}

\usepackage{algorithm}
\usepackage{algpseudocode}
\usepackage{tabu}
\usepackage{placeins}
\usepackage{titlesec}
\usepackage{caption}
\usepackage{stfloats}
\graphicspath{{figures/}}
\hypersetup{hidelinks,pdftitle={Flow Distorted Plane Waves},
pdfauthor={Zekun Shi, Jiaxi Zhao, Tianbo Li, Stephen Gregory Dale, Min Lin, Giovanni Vignale, Kenji Kawaguchi}}
\makeatletter
\renewcommand\normalsize{\@setfontsize\normalsize{10bp}{11.1bp}%
\abovedisplayskip 6bp plus 2bp minus 2bp
\belowdisplayskip 6bp plus 2bp minus 2bp
\abovedisplayshortskip 2bp plus 2bp
\belowdisplayshortskip 4bp plus 2bp minus 2bp}
\makeatother
\normalsize
\titleformat{\section}{\normalfont\sffamily\bfseries\fontsize{10bp}{11.1bp}\selectfont}{\thesection.}{0.5em}{}
\titleformat{\subsection}{\normalfont\bfseries\fontsize{10bp}{11.1bp}\selectfont}{\thesubsection.}{0.5em}{}
\titlespacing*{\section}{0pt}{10bp plus 2bp}{4bp}
\titlespacing*{\subsection}{0pt}{7bp plus 2bp}{3bp}
\titlespacing*{\paragraph}{0pt}{5bp plus 1bp}{0.6em}

\begin{document}
\twocolumn[\begin{@twocolumnfalse}
{\raggedright\sffamily\bfseries\fontsize{17bp}{19bp}\selectfont Flow Distorted Plane Waves\par}
\vspace{8bp}
{\raggedright\fontsize{11bp}{13bp}\selectfont
Zekun Shi\textsuperscript{1,2}, Jiaxi Zhao\textsuperscript{1}, Tianbo Li\textsuperscript{1}, Stephen Gregory Dale\textsuperscript{3}, Min Lin\textsuperscript{1},\\
Giovanni Vignale\textsuperscript{3}, and Kenji Kawaguchi\textsuperscript{2}\par}
\vspace{5bp}
{\raggedright\small
\textsuperscript{1}Sea AI Lab, Singapore\\
\textsuperscript{2}School of Computing, National University of Singapore\\
\textsuperscript{3}Institute for Functional Intelligent Materials (I-FIM), National University of Singapore\\
\href{mailto:zekun.shi@comp.nus.edu.sg}{\texttt{zekun.shi@comp.nus.edu.sg}}\par}
\vspace{10bp}
\noindent\textbf{ABSTRACT: }Plane waves resolve the sharp variation of all-electron orbitals near a nucleus only at the cost of the same fine resolution throughout the crystal. We introduce flow distorted plane waves, in which a coordinate map composed of symmetry-preserving layers concentrates the resolution near the nuclei and is optimized for the total energy under a compression limit that makes the optimization robust. For diamond, cubic BN, 3C-SiC, MgO and silicon with point nuclei, energies and bands converge to full-potential results on much coarser grids than with uniform plane waves, and on the same grid the energy errors are smaller than with the maps of previous distorted-plane-wave methods, mainly because layers can be composed. Flow distorted plane waves thus bring all-electron accuracy within reach of a plane-wave basis of moderate size, with a compact coordinate map in place of pseudopotentials or atom-centered functions.
\vspace{12bp}
\end{@twocolumnfalse}]
\section{Introduction}

The numerical accuracy of Kohn--Sham density functional theory (DFT) \citep{hohenberg64_inhom_elect_gas,kohn65_self_consis_equat_includ_exchan_correl_effec} for a periodic solid is set by the choice of basis. Plane waves (PW)~\citep{bloch29_ueber_quant_elekt_krist} are the standard basis for crystals and offer two well-known advantages. First, fast Fourier transforms (FFTs) apply operators in $\order{M\log M}$ operations for $M$ grid points. Second, convergence is governed by a single kinetic-energy cutoff. The difficulty is that their spatial resolution is \emph{uniform}, so a grid fine enough to resolve the cusp of an all-electron orbital at a nucleus must be used throughout the cell, including the interstitial region, where the orbitals are smooth. Pseudopotentials sidestep this cost by removing the core electrons, but this changes the system being simulated and leaves the uniform resolution of the basis as it is.

Distorted plane waves (DPW) address this limitation directly in the basis. In the formulation introduced by \citet{gygi92_adapt_rieman_metric_plane_wave,gygi93_elect_struc_calcul_adapt_coord} and developed for solids by \citet{hamann95_adapt_curvil_coord,hamann95_band_struc_adapt_curvil_coord}, the orbitals are expanded in plane waves of a curvilinear coordinate system whose geometry is optimized together with the electronic states. Because the coordinate map is a diffeomorphism of the unit cell, orthonormality, FFT efficiency and the single cutoff all carry over, while spatial resolution follows the electrons. In those calculations, which used norm-conserving pseudopotentials for the nuclei, the map was parameterized as a general vector field regularized by adding a shear elastic energy to the total energy; in Hamann's solid-state calculations, the forces on its coefficients were also symmetrized over the space group. All-electron DPW calculations were explored by \citet{devenyi94_adapt_rieman_metric_all_elect}, who solved the Poisson equation on the distorted grid by minimizing its energy functional, evaluated the electron--nucleus energy from the electronic electrostatic potential at the nuclei, and generated the map from a model attraction between grid points and ions rather than from the total energy. They tested this scheme on diamond, and we compare their Poisson solve with ours in Appendix~\ref{app:poisson}. Related adaptive-coordinate ideas have also been developed for real-space calculations \citep{gygi95_real_space_adapt_coord_elect_struc_calcul,zumbach96_adapt_coord_real_space_elect,modine97_adapt_coord_real_space_elect}, local-scaling transformations \citep{zumbach83_new_approac_to_calcul_densit_funct,bokanowski96_defor_densit_funct_molec_quant}, and adaptive diagonal bases \citep{lindsey24_fast_spect_accur_const_adapt}, while \citet{gygi23_all_elect_plane_wave_elect_struc_calcul} recently obtained all-electron PW results using an analytic norm-conserving regularization of the nuclear Coulomb potential.

An adaptive coordinate map is an invertible function with trainable parameters, which is what machine learning calls a normalizing flow. Learned components now appear in many ab initio methods \citep{pfau20_solut_many_elect_schroed_equat,gerard22_gold_schroed,glehn23_self_atten_ansat_ab_quant_chemis,vivas22_neural_networ_quant_states,camargo23_orbit_free_densit_funct_theor}, and flows have been constructed on the torus \citep{rezende20_normal_flows_tori_spher,wirnsberger22_normal_flows_atomic_solid}, the domain of a periodic unit cell. This view suggests two ways to improve the map. First, the symmetry of the crystal can be built into the parameterization, so that it holds at every step of the optimization. Second, a more flexible map can be formed by composing simple layers, since deep networks can represent functions that shallow ones reach only with far more parameters \citep{telgarsky16_benef_depth_neural_networ,eldan16_power_depth_feedf_neural_networ}. Composed maps and flows have been used before for related purposes. \citet{lindsey24_fast_spect_accur_const_adapt} compose several maps to build an adaptive diagonal basis for atoms and small molecules, but they prescribe the density of grid points instead of optimizing the map for the energy. \citet{saleh25_comput_excit_states_molec_normal_flows} optimize a normalizing flow variationally, but for the vibrations of molecules. Here the composed map is optimized for the self-consistent Kohn--Sham energy of the electrons in a crystal. Its layers keep the space-group symmetry, and a limit on the compression keeps the map invertible.

Here we follow both ideas in flow distorted plane waves (FDPW), and apply the method to all-electron and pseudopotential calculations. Our main contributions are:
\begin{enumerate}
\item \textbf{Accelerated convergence.} FDPW converges energies and bands on much coarser grids than uniform plane waves, and on a given grid it attains smaller energy errors than the maps of earlier DPW methods. We benchmark point-nucleus calculations in diamond, c-BN, 3C-SiC, MgO and silicon against full-potential linearized augmented-plane-wave (FP-LAPW) references, and test norm-conserving pseudopotentials against converged plane waves (Appendix~\ref{app:pp}). The key point is that the improvement over previous DPW maps comes from composing layers; when the total parameter count is held fixed, distributing parameters across more layers lowers the energy error.
\item \textbf{Robustness.} Earlier DPW methods restrain deformation through a shear elastic penalty whose strength must be chosen. We replace this penalty with a compression limit. The limit is not built into the parameterization of the map. It is a constraint on the map coefficients, which the map optimizer enforces at every update while it minimizes the total energy alone. One value of the limit serves all solids with point nuclei, and a separate step certifies invertibility between grid points. Combined with the built-in symmetry of the scalar potential, this compression limit proves more robust than a shear penalty in both solids we test. A weak penalty leaves the quadrature unreliable and a strong one raises the energy error, whereas symmetric maps under the compression limit reach similar and lower errors from different starts.
\item \textbf{Parameter efficiency.} Taking the displacement as the gradient of an invariant scalar potential replaces the three components of a vector field with one scalar function. At the same coordinate cutoff, the resulting symmetric potential map requires fewer parameters than a space-group-projected symmetric vector field while achieving comparable accuracy on a fine grid.
\end{enumerate}

\section{Flow distorted plane waves} \label{sec:fdpw}

\begin{figure*}[t]
  \centering
  \includegraphics[width=\linewidth]{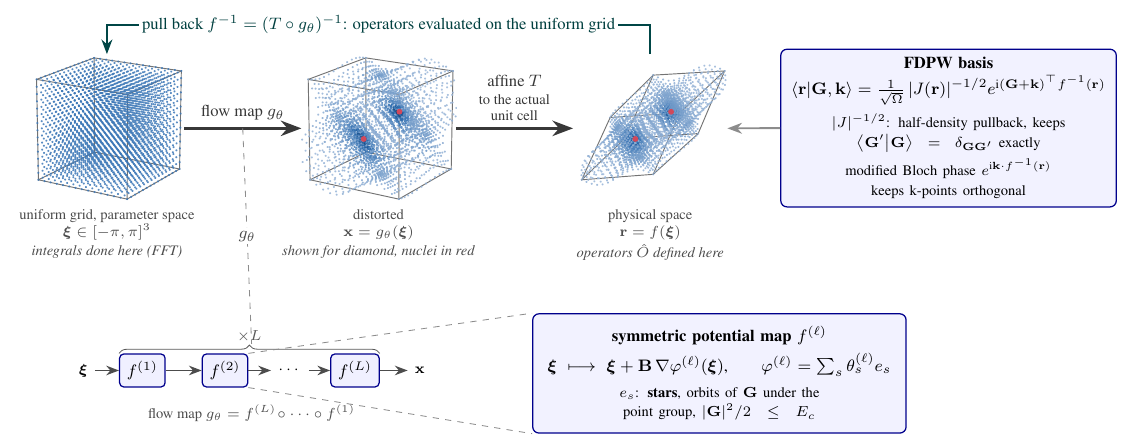}
  \caption{\textbf{Flow-distorted plane waves (FDPW).} The flow map, a composition of $L$ symmetric potential maps, and an affine map $T$ take the uniform parameter grid to the unit cell; every integral except that of the nuclear potential is still evaluated on the uniform grid by FFT.}
  \label{fig:arch}
\end{figure*}

\subsection{Basis and coordinate map} \label{sec:map}

\paragraph{Distorted plane waves.} Let $f = T\circ g$ map parameter space $\Omega=[-\pi,\pi]^3$, with coordinate $\bm\xi$ and volume also written $\Omega=(2\pi)^3$, to the unit cell, with $T$ the affine map fixed by the lattice vectors and $g$ the learned distortion (Figure~\ref{fig:arch}). The map acts as a pushforward: $g$ takes the uniform grid on $\Omega$ to a distorted grid that concentrates points where resolution is needed, while every integral except that of the nuclear potential is still evaluated on the uniform grid. With $J=\partial f/\partial\bm\xi$, $\vb{G}$ the reciprocal vectors of the parameter cell, and $\vb{k}$ a Brillouin-zone point in the same coordinates,
\begin{equation}
  \braket{\vb{r}}{\vb{G},\vb{k}} \;=\; \frac{1}{\sqrt{\Omega}}\,\abs{J(\vb{r})}^{-1/2}\, e^{\I (\vb{G}+\vb{k})^{\top} f^{-1}(\vb{r})} .
  \label{eq:basis}
\end{equation}
This basis is a distorted plane wave: an ordinary plane wave in $\bm\xi$ composed with $f^{-1}$, so its oscillations are compressed where the map concentrates grid points, giving finer resolution there. The factor $\abs{J}^{-1/2}$ is the pullback on the half-density bundle, which makes the map unitary so that plane-wave orthonormality $\braket{\vb{G}'}{\vb{G}}=\delta_{\vb{G}\vb{G}'}$ is preserved exactly. Following \citet{hamann95_band_struc_adapt_curvil_coord}, the Bloch phase is modified from $e^{\I\vb{k}\cdot\vb{r}}$ to $e^{\I\vb{k}\cdot f^{-1}(\vb{r})}$, which adds $\vb{k}$ to $\vb{G}$ and still satisfies Bloch's theorem, so the Hamiltonian stays block diagonal in $\vb{k}$ and the Brillouin zone decouples exactly as for plane waves. Setting $g=\mathrm{id}$ returns plain plane waves, so this is a strict generalization.

\paragraph{Symmetric potential map.} We take the displacement to be the gradient of a band-limited, space-group-\emph{invariant} scalar potential $\varphi$,
\begin{equation}
  \bm\xi \;\longmapsto\; \bm\xi + \vb{B}\,\nabla\varphi(\bm\xi),
  \qquad \varphi(\bm\xi)=\sum_s \theta_s\, e_s(\bm\xi),
  \label{eq:iplayer}
\end{equation}
with $\vb{B}=(2\pi)^2(\vb{A}\vb{A}^\top)^{-1}$, where $\vb{A}$ is the matrix whose rows are the lattice vectors, $\bm\theta=(\theta_s)_s$ collects the trainable coefficients, and the $e_s$ are the \emph{stars}: sums of plane waves over space-group orbits of the reciprocal lattice (Appendix~\ref{app:sym}), truncated at a coordinate cutoff $E_c$. The stars carry the full space group, including its nonsymmorphic phases, so the map is equivariant for every $\bm\theta$ and stays symmetric at every step of the optimization. We call Eq.~\eqref{eq:iplayer} the symmetric potential map.

\paragraph{Composition.} The flow map is the composition $g_{\bm\theta}=f^{(L)}\circ\cdots\circ f^{(1)}$ of $L$ symmetric potential maps, which we call its layers. Each layer has its own coefficients $\bm\theta^{(\ell)}$, and the full map is $f=T\circ g_{\bm\theta}$. Equivariance and invertibility are both closed under composition, so a deep flow map keeps the crystal symmetry and is invertible as long as each of its layers is. Composition also enriches the map. Each layer acts in the coordinates already distorted by the layers before it, so a few smooth layers can form sharp features near the nuclei that a single layer resolves only with a larger cutoff. The number of layers is the depth of the map and the number of stars in a layer, set by $E_c$, its width. The optimization begins with the first layer, while the coefficients of the others are zero and these layers are the identity. It then continues with all layers together.

\subsection{Energy and band structure} \label{sec:electronic}

\paragraph{Basis and quadrature grids.} A spherical kinetic-energy cutoff restricts the orbital coefficients within an $N^3$ FFT grid. The orbital basis therefore has fewer than $N^3$ functions. We evaluate products on a finer grid and integrate the nuclear potential separately. Increasing the quadrature resolution at fixed orbital coefficients tests integration error independently of basis size. For the bands in Figure~\ref{fig:bandalign} we retain complete little-group orbits at each path point (Appendix~\ref{app:sym}).

\paragraph{Operators.} Matrix elements are integrals over \emph{parameter} space, where the grid is uniform, so orbitals follow from their coefficients by FFT and every electronic energy term except the nuclear attraction is a quadrature on that grid. Figure~\ref{fig:commdiag} gives the correspondence in full, with the symbols defined in the figure and in Appendix~\ref{app:pullback}: local potentials stay diagonal, the kinetic operator becomes Laplace--Beltrami and is evaluated by spectral derivatives, and the one term that needs an iterative solve is the Hartree potential, where the reciprocal-space $1/\norm{\vb{G}}^2$ form is replaced by a preconditioned conjugate-gradient (PCG) solve of the pulled-back Poisson equation, warm-started across self-consistent field (SCF) steps (Appendix~\ref{app:poisson}). The local pseudopotential is evaluated on the distorted grid by nonuniform FFT (NUFFT) \citep{barnett20_alias_fourier}. The nonlocal projectors are evaluated there in real space from their radial functions and acquire the half-density weight (Appendix~\ref{app:pullback}). Gradient-corrected functionals enter through the covariant density gradient alone (Appendix~\ref{app:gga}).

\begin{figure*}[t]
  \centering
  \includegraphics[width=\linewidth]{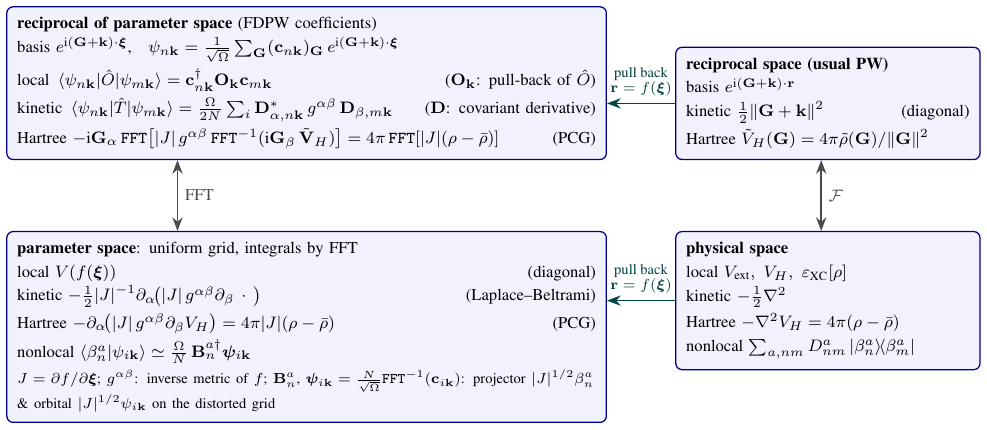}
  \caption{\textbf{Operators pull back to a uniform grid.} Right: the Kohn--Sham operators in physical space and their plane-wave forms. Left: the same operators after pullback by $f$; setting $g=\mathrm{id}$ recovers plane waves. Symbols are defined in the figure and in Appendix~\ref{app:pullback}. $N$ here counts all grid points, and $D^a_{nm}$ are the coefficients of the nonlocal pseudopotential.}
  \label{fig:commdiag}
\end{figure*}

\paragraph{Variational adaptation.} The ground state is the joint minimum of the total energy over the orbital coefficients $\vb{c}$, one vector per band and k-point, and the map parameters $\bm\theta$,
\begin{equation}
  \vb{c}^\star,\bm\theta^\star = \argmin_{\vb{c}^{\dagger}\vb{c}=\vb{I},\;\bm\theta}\; E_{\text{tot}}(\vb{c},\bm\theta,\vb{V}_H),
  \label{eq:varopt}
\end{equation}
solved by alternating self-consistent orbital optimization and map updates. With the map fixed, the Kohn--Sham Hamiltonian is diagonalized by the locally optimal block preconditioned conjugate-gradient method (LOBPCG) \citep{knyazev01_towar_optim_precon_eigen} and the density is mixed by Pulay's direct inversion in the iterative subspace \citep{pulay80_conver_accel_iterat_sequen}. The Hartree potential follows from the Poisson equation, which we solve by preconditioned conjugate gradients (PCG). During the self-consistent iterations it is solved only approximately, to a tolerance that decreases with the density residual. The derivative of the energy with respect to the map needs a more accurate solution, once for each map (Appendix~\ref{app:poisson}). With a converged orbital block and Hartree potential, stationarity makes the partial derivative with respect to the map equal to the derivative of the optimized energy. This derivative includes the Hartree contribution and the dependence of the physical neutralizing background on the map.

The first map comes from free atoms. Near the nuclei, where the map does most of its work, the orbitals of a crystal resemble those of the free atoms. We therefore start from the map whose basis represents the atomic orbitals best, which takes no self-consistent calculation. The map is then updated by sequential quadratic programming within a trust region. The second derivatives of the energy are modeled from the part of the displaced orbitals that the basis cannot represent, and they are corrected by quasi-Newton (BFGS) updates (Appendix~\ref{app:optim}). Every step respects the compression limit of Section~\ref{sec:limit}.

\paragraph{Band structure.} Bands are computed non-self-consistently at the converged density. The pulled-back Hamiltonian is applied matrix-free at each k-point of the path, never formed, and its lowest eigenpairs are found by block Davidson \citep{davidson75_iterat_calcul} preconditioned by the kinetic diagonal and the cell average of the local potential, as in a plane-wave code \citep{giannozzi09_quant_espres}, warm-started from the previous k-point. Appendix~\ref{app:pullback} gives the operator.

\paragraph{Stages of a calculation.} Algorithm~\ref{alg:fdpw} outlines a calculation. The first stage optimizes the map, first for free atoms and then for the crystal at $\Gamma$. The second converges the density on the dense k-point mesh with the map frozen. The third computes the bands non-self-consistently (NSCF) at that density. Within a stage each solver starts from the previous solution. When the map changes, the orbitals, the density and the Hartree potential are moved with it, so that to first order they stay in place in physical space. With irreducible k-points we symmetrize the output density. Pseudopotentials add the nonlocal projectors to $H_{\vb{k}}$. The last two stages are those of a plane-wave code, which has $g=\mathrm{id}$ and a diagonal Poisson equation.

\begin{algorithm}[!t]
\caption{All-electron ground state (SCF) and bands (NSCF)}
\label{alg:fdpw}
\small
\begin{algorithmic}[1]
\Function{SCF}{$f$, k-points, $\vb{c}$, $\rho$, $V_H$, $\epsilon$}
  \State Evaluate $j$, $g^{-1}$ and $V_{\rm ext}$ for the map $f$
  \State $\tau\gets$ loose tolerance
  \Loop
    \State $V_H\gets$ approximate solution of Eq.~\eqref{eq:poisson} for $\rho$
    \Statex \hspace{\algorithmicindent}\hspace{\algorithmicindent}(PCG from the last $V_H$ to tolerance $\tau$)
    \State $V\gets V_{\rm ext}+V_H+V_{\rm xc}[\rho]$
    \ForAll{k-points $\vb{k}$}
      \State $\varepsilon_{\vb{k}},\vb{c}_{\vb{k}}\gets$ lowest states of $H_{\vb{k}}[V]$ (LOBPCG)
    \EndFor
    \State $\rho'\gets j^{-1}\sum_{n\vb{k}}w_{\vb{k}}\,o_{n\vb{k}}\,|u_{n\vb{k}}|^2$, $E\gets$ total energy
    \If{$E$ changes by less than $\epsilon$ and $\rho'-\rho$ is small}
      \State \Return $\vb{c}$, $\rho'$, $V_H$, $E$
    \EndIf
    \State $\tau\gets$ fraction of the residual $\norm{\rho'-\rho}$
    \State $\rho\gets$ Pulay mixing of $\rho$ and $\rho'$
  \EndLoop
\EndFunction
\Statex
\Statex \textbf{Stage 1: map at $\Gamma$}
\State $\bm\theta\gets$ map for free atoms, Eq.~\eqref{eq:atoms}, within the limit
\Statex \hspace{\algorithmicindent}of Eq.~\eqref{eq:limit} (first layer, then all $L$ layers)
\State $\vb{c},\rho\gets$ atomic guess; $V_H\gets0$
\State $\vb{c},\rho,V_H,E\gets$ \Call{SCF}{$f_{\bm\theta}$, $\Gamma$, $\vb{c}$, $\rho$, $V_H$, $\epsilon$}
\State $V_H,E,\vb{h}\gets$ accurate Poisson solve, energy and $\partial E/\partial\bm\theta$
\Statex \hspace{\algorithmicindent}at fixed $\vb{c}$ and $\rho$
\Repeat
  \State $\bm\delta\gets$ step of Eq.~\eqref{eq:limit-step} within the trust radius
  \State Correct $\bm\delta$ if $\bm\theta+\bm\delta$ violates Eq.~\eqref{eq:limit}
  \State $\vb{c}',\rho',V_H'\gets\vb{c},\rho,V_H$ moved with the map
  \State $\epsilon\gets$ fraction of the predicted decrease of $E$
  \State $\vb{c}',\rho',V_H',E'\gets$ \Call{SCF}{$f_{\bm\theta+\bm\delta}$, $\Gamma$, $\vb{c}'$, $\rho'$, $V_H'$, $\epsilon$}
  \State $V_H',E',\vb{h}'\gets$ accurate Poisson solve as above
  \State Update $\vb{M}$ and the trust radius
  \State \textbf{if} $E'$ is low enough \textbf{then} accept $\bm\theta+\bm\delta$ and its solution
\Until{several steps have hardly lowered $E$}
\Statex
\Statex \textbf{Stage 2: SCF on the dense mesh, map frozen}
\State $\vb{c},\rho\gets$ atomic guess on the dense mesh; $V_H\gets0$
\State $\vb{c},\rho,V_H,E\gets$ \Call{SCF}{$f_{\bm\theta}$, dense mesh, $\vb{c}$, $\rho$, $V_H$, $\epsilon$}
\Statex
\Statex \textbf{Stage 3: NSCF bands, map and density frozen}
\State $V\gets V_{\rm ext}+V_H+V_{\rm xc}[\rho]$
\ForAll{$\vb{k}$ along the path}
  \State $\varepsilon_{\vb{k}}\gets$ lowest states of $H_{\vb{k}}[V]$ (block Davidson)
\EndFor
\end{algorithmic}
\end{algorithm}

\subsection{Compression limit} \label{sec:limit}

Optimizing the map lowers the energy by drawing grid points toward the nuclei, but the discretized energy itself does not tell us when to stop. If the grid is compressed too far, the integrands vary faster than the quadrature can follow and the computed energy can fall below the true one. In the extreme case the map folds and is no longer invertible. Previous DPW methods hold the map back with a shear energy \citep{gygi93_elect_struc_calcul_adapt_coord,hamann95_adapt_curvil_coord}. Such a penalty acts on every deformation, including those that improve the basis, and its strength has to be chosen. We instead limit the compression itself and leave the map otherwise free.

Let $\vb{F}(\bm\xi)=J(\bm\xi)J_T^{-1}$ be the deformation of the grid relative to the undistorted one, with $J_T$ the constant Jacobian of $T$. For a single layer $\vb{F}$ is symmetric, and $\lambda_{\min}(\bm\xi)$ denotes its smallest eigenvalue, including the sign. For a composition or a general vector field $\vb{F}$ need not be symmetric, and $\lambda_{\min}(\bm\xi)$ denotes its smallest singular value. As long as the map does not fold, $\lambda_{\min}$ is the factor by which the grid spacing shrinks along the most compressed direction. We determine the map from
\begin{equation}
\begin{aligned}
  \min_{\bm\theta}\ E(\bm\theta)\quad\text{subject to}\quad & \lambda_{\min}(\bm\xi_i;\bm\theta)\ge\lambda_0,\\
  & \det\vb{F}(\bm\xi_i;\bm\theta)>0
\end{aligned}
  \label{eq:limit}
\end{equation}
at every point $\bm\xi_i$ of the density grid, where $E$ is the self-consistent total energy. No term is added to the energy, so among all maps that satisfy the limit the energy alone decides. Since $\lambda_0$ is a ratio of two grid spacings, it is a pure number and does not have to be rescaled from one solid to another. We use $\lambda_0=0.01$ for point nuclei, unless stated otherwise, so that at no point of the density grid does the spacing shrink below $1\%$ of its value on the uniform grid. The maps of Table~\ref{tab:elastic} and those for pseudopotentials use $\lambda_0=0.03$.

For a single layer the condition is particularly simple. In the Cartesian coordinates $\vb{x}=T\bm\xi$ of the undistorted grid the layer displaces each point by $\nabla_{\vb{x}}\varphi$, so that $\vb{F}=I+\nabla_{\vb{x}}\nabla_{\vb{x}}\varphi$ is symmetric and $\vb{F}-I$ is linear in $\bm\theta$. The smallest eigenvalue is then a concave function of the coefficients, Eq.~\eqref{eq:limit} is a convex constraint, and the determinant condition holds automatically. For a composition a singular value cannot detect a change of orientation, which is why the determinant is checked separately.

The limit is enforced at every step of the optimization. At the grid points where $\lambda_{\min}$ is close to $\lambda_0$ we linearize it in the coefficients, and the search direction $\bm\delta$ solves the quadratic problem
\begin{equation}
\begin{aligned}
  &\min_{\bm\delta}\ \vb{h}\cdot\bm\delta+\tfrac12\,\bm\delta^{\top}\vb{M}\,\bm\delta\\
  &\text{subject to}\quad \lambda_{\min}(\bm\xi_i)+\frac{\partial\lambda_{\min}(\bm\xi_i)}{\partial\bm\theta}\cdot\bm\delta\ge\lambda_0,
\end{aligned}
  \label{eq:limit-step}
\end{equation}
where $\vb{h}=\partial E/\partial\bm\theta$ and $\vb{M}$ is the model of the second derivatives. A trust radius bounds the length of $\bm\delta$ (Appendix~\ref{app:optim}). A map that has reached the limit can therefore still move along it toward lower energy, instead of stopping there. Because $\lambda_{\min}$ is not linear in $\bm\theta$, a trial map may nevertheless cross the limit. We then linearize the limit again at the trial map and return to the allowed side by the shortest change of the coefficients that suffices (Appendix~\ref{app:certif}). If this fails, we shorten the step. No map that violates the limit is accepted in the crystal. The optimization ends when several steps have hardly lowered the energy.

Equation~\eqref{eq:limit} constrains the map at the grid points only. After the optimization we therefore certify invertibility between them. Each $\varphi$ is a finite Fourier series, whose coefficients bound how much $\vb{F}$ can change within a cell around a grid point. For each layer we subdivide the cells until the resulting lower bound on $\lambda_{\min}$ is positive in all of them. This proves that every layer is invertible, and hence that their composition is. Appendix~\ref{app:certif} derives the constraint gradients, the correction of a trial map and the bound.

\section{Experiments} \label{sec:exp}

\begin{figure*}[!t]
\centering
\includegraphics[width=.973\linewidth]{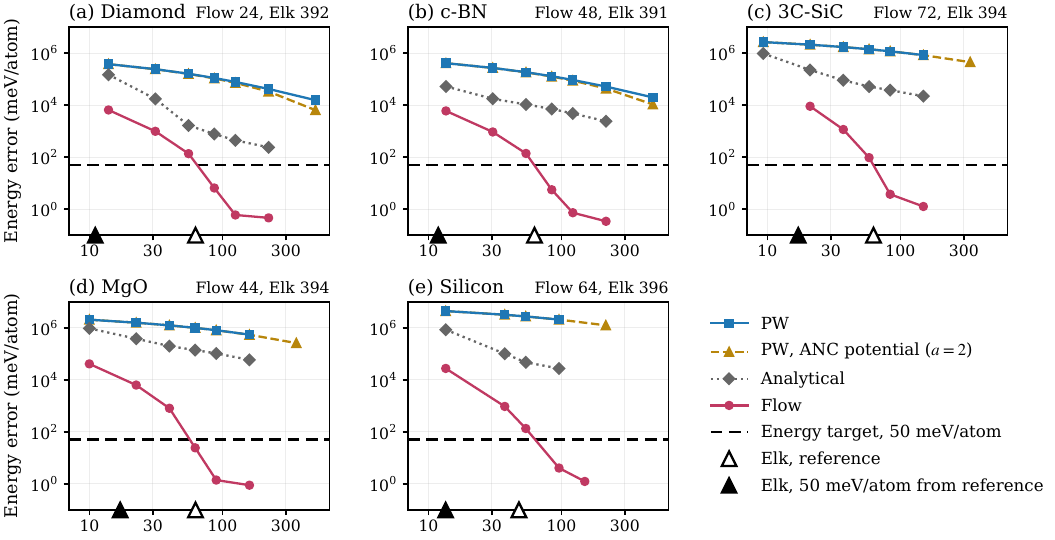}
\caption{Energy error relative to Elk on the $10^3$ mesh (vertical) against the orbital cutoff in Ha (horizontal). Titles give the number of parameters of the four-layer flow map and of local orbitals in Elk (Table~\ref{tab:basis}). Triangles on the axis mark interstitial cutoffs of Elk: open, the reference calculation; filled, $50$\,meV/atom from the reference (Appendix~\ref{app:hyper}). ANC denotes plane waves with the regularized nuclear potential of \citet{gygi23_all_elect_plane_wave_elect_struc_calcul}.}
\label{fig:convergence}
\end{figure*}

\subsection{Baselines} \label{sec:baselines}

We compare the flow map with uniform plane waves (PW), with and without the analytic norm-conserving (ANC) regularization of the nuclear potential \citep{gygi23_all_elect_plane_wave_elect_struc_calcul}, and with two kinds of coordinate map from earlier work.

\paragraph{Vector fields of Gygi and Hamann.} \citet{gygi93_elect_struc_calcul_adapt_coord} and \citet{hamann95_band_struc_adapt_curvil_coord} expand each component of the displacement in Fourier modes,
\begin{equation}
  f_{\rm H}(\bm\xi)=T\Big(\bm\xi+\sum_{\vb{n}}\vb{c}_{\vb{n}}\,e^{\I\vb{n}\cdot\bm\xi}\Big),\qquad \vb{c}_{-\vb{n}}=\vb{c}_{\vb{n}}^{*},
  \label{eq:hamann-map}
\end{equation}
where the sum runs over the indices $\vb{n}\in\mathbb{Z}^3$ with $0<\tfrac12\norm{\vb{G}_{\vb{n}}}^2\le E_c$ and $\vb{G}_{\vb{n}}=2\pi\,\vb{n}\vb{A}^{-\top}$ is the physical reciprocal vector. The parameters are the complex vectors $\vb{c}_{\vb{n}}\in\mathbb{C}^3$. The symmetric potential map is the special case $\vb{c}_{\vb{n}}=\I\,\varphi_{\vb{n}}\,\vb{n}\vb{B}$, with $\varphi_{\vb{n}}$ the Fourier coefficients of $\varphi$: one complex number per reciprocal vector instead of three. The gradient keeps the longitudinal component, along $\vb{n}\vb{B}$, so the map is curl free. The transverse components it discards are divergence free and do not change the local volume to first order. Table~\ref{tab:fourier} summarizes how the two methods differ. We refer to Eq.~\eqref{eq:hamann-map} as the general vector field and, with its coefficients projected onto the space group, as the symmetric vector field (Appendix~\ref{app:fourier}).

\paragraph{Analytical map.} The analytical map is prescribed by the atomic positions and needs no optimization. Maps fixed by the atomic positions go back to \citet{devenyi94_adapt_rieman_metric_all_elect}, who minimized a model energy of the grid points, and to \citet{gygi95_ab_initiom_dynam_adapt_coord}, who gave an explicit formula. \citet{hamann01_compar_global_local_adapt_coord} compared the explicit kind with globally adaptive coordinates in solids. We take the target grid density to be a sum of periodic Gaussians of width $\sigma$ at the nuclei $\vb{R}_a$, weighted by their charges $Z_a$. To first order in the displacement this gives a Poisson equation for $\varphi$ (Appendix~\ref{app:analytical}), and with $\vb{x}=T(\bm\xi)$ the undistorted grid point the map is
\begin{equation}
  f_{\rm A}(\bm\xi)=\vb{x}-\lambda\sum_{\vb{n}}\gamma_{\vb{n}}\vb{G}_{\vb{n}}\sum_a Z_a\sin\!\big(\vb{G}_{\vb{n}}\cdot(\vb{x}-\vb{R}_a)\big).
  \label{eq:analytical-map}
\end{equation}
with $\gamma_{\vb{n}}=e^{-\sigma^2\norm{\vb{G}_{\vb{n}}}^2/2}/\norm{\vb{G}_{\vb{n}}}^2$. Each grid point moves toward the nuclei, up the gradient of the electrostatic potential of the Gaussian charges. This is a symmetric potential map whose coefficients are prescribed by geometry. We use $\sigma=0.6$\,bohr and $E_c=9$\,Ha. Appendix~\ref{app:analytical} specifies the strength $\lambda$. Figure~\ref{fig:grids4} compares how the analytical map, a general vector field, a single symmetric potential map and the four-layer flow deform the same grid in 3C-SiC.

\subsection{Accelerated convergence} \label{sec:all-electron}

\paragraph{Computational setup.} We use spin-restricted, nonrelativistic PBE \citep{perdew96_gener_gradien_approx_made_simpl} with point nuclei in the two-atom primitive cells of diamond, cubic BN, 3C-SiC, MgO and silicon. For each solid and orbital grid we calculate the flow map at $\Gamma$, freeze its coefficients and solve the electronic problem again on a $10^3$ mesh. We use this same mesh for plane waves with and without the ANC regularization, the analytical map and the Elk full-potential reference \citep{elk_code}. Table~\ref{tab:basis} lists the orbital cutoff that belongs to each grid. For the distorted bases it refers to the undistorted coordinates.

For the $10^3$ comparison every flow map has four layers with a coordinate cutoff of $9$\,Ha and satisfies $\lambda_{\min}\ge 0.01$. We optimize it at $\Gamma$ on each grid. We fix the coordinate cutoff rather than the number of parameters, as is usual for the orbital cutoff. Maps of the same depth therefore have different numbers of parameters in different crystals (Table~\ref{tab:flow} in Appendix~\ref{app:hyper}). A larger unit cell has more reciprocal vectors within the cutoff, and a higher symmetry lets more of them share one coefficient.

For bulk energetics and phase stability, we set a ceiling of $50$\,meV/atom on the total-energy error, about $2k_{\rm B}T$ per atom at room temperature. This is below the mean absolute errors of PBE and SCAN for decomposition energies \citep{bartel19_role_decom_react_asses_first}. It does not resolve small energy differences between polymorphs or phases near the convex hull \citep{sun16_thermod_scale_inorg_cryst_metas}.

The band gap is intensive. Our absolute gap error target of $100$\,meV matches a convergence criterion for high-throughput $GW$ calculations \citep{vansetten17_autom_method_large_scale_valid} and lies below the mean absolute gap error of HSE06~\citep{borlido19_large_scale_bench_exchan_correl}.

\begin{figure*}[!t]
\centering
\includegraphics[width=\linewidth]{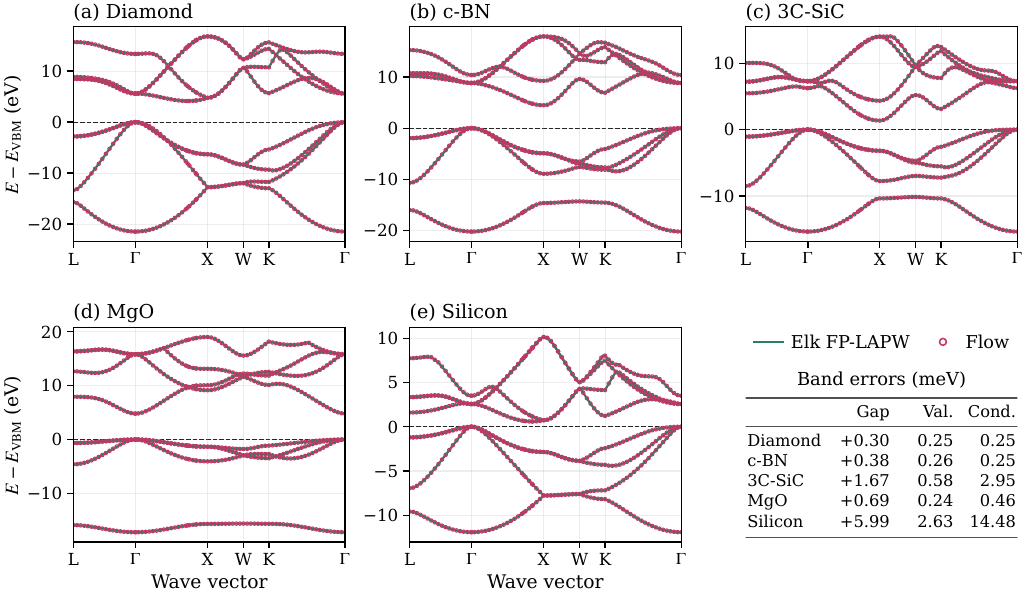}
\caption{All-electron flow bands at $N=24$ with the map optimized at $\Gamma$ and held fixed on the $10^3$ mesh, compared with Elk.}
\label{fig:bandalign}
\end{figure*}

\paragraph{Energy.} The flow gives the smallest energy error at every $N$ shared by all bases (Figure~\ref{fig:convergence}). It meets the energy target in all five solids. Elk meets it at a lower orbital cutoff, because its basis also contains radial functions and local orbitals inside atomic spheres, whereas the flow uses plane waves alone. The ANC potential lowers the PW error in diamond and c-BN, but it converges much more slowly than the flow. In 3C-SiC, MgO and silicon it stays close to plain PW. We refine the quadrature at fixed map and orbital coefficients (Appendix~\ref{app:hyper}).

\paragraph{Bands.} We align each spectrum at its valence-band maximum (VBM). For all five solids, the flow bands follow Elk along L--$\Gamma$--X--W--K--$\Gamma$ (Figure~\ref{fig:bandalign}). The inset gives the gap difference (flow minus Elk) and the valence and conduction root-mean-square errors (RMSEs). Appendix~\ref{app:banderr} shows how these errors converge with $N$ for plane waves, the analytical map and the flow.

\paragraph{Wall time.} We time plane waves with and without the ANC regularization, the analytical map and the flow in our own implementation, so that every method uses the same solvers and convergence thresholds on the same type of GPU (Appendix~\ref{app:time}). Optimizing the map makes the flow slower than uniform plane waves. For diamond and c-BN, the flow and the analytical map take about the same time. In return, the flow’s energy error is far smaller than that of every baseline in all five solids, which makes the added time worthwhile. All of the methods can still be made faster, so the comparison reflects their present implementations and not their limits.

\paragraph{Comparison with previous distorted plane waves.} Previous methods use a map prescribed by the atoms or a single vector field whose deformation is limited by a shear energy. The analytical map represents the first kind. Its energy errors are larger than those of the flow on every shared grid (Figure~\ref{fig:convergence}). Table~\ref{tab:elastic} covers the second kind, with and without symmetry, on one grid in diamond and in 3C-SiC. The four-layer flow map gives a smaller refined error than every vector field with a shear energy in both solids. The gain comes from composing layers. The compression limit only keeps the map regular: in diamond, the symmetric vector field reaches the same error with the limit as without any control. Under the same limit a map without composition, whether vector field or symmetric potential map, stays well above the four-layer flow map in both solids.

\paragraph{Composition.} Deep learning theory suggests that depth adds more expressivity than width \citep{telgarsky16_benef_depth_neural_networ,eldan16_power_depth_feedf_neural_networ}. To show that this holds for coordinate maps, we compare deep and wide maps with the same number of parameters (last block of Table~\ref{tab:elastic}). The wide map is a single layer with a high coordinate cutoff, the deep map composes four layers with a low cutoff, and a two-layer map lies in between. In both solids the error decreases as the same parameters are distributed over more layers, even though each layer is then smoother. Depth therefore uses the parameters more effectively than width. Figure~\ref{fig:layers4} shows the layers of one map.

\paragraph{Pseudopotentials.} The same construction works with norm-conserving pseudopotentials (Appendix~\ref{app:pp}). The acceleration is smaller than with point nuclei, because the pseudopotential already takes care of the tight core region to a certain extent. In rutile TiO$_2$ and stishovite, where plane waves still converge slowly, the flow lowers the gap and energy errors on every grid. In diamond, MgO and silicon plane waves already converge quickly, and the gain is small.

\subsection{Robustness} \label{sec:symmetry}

\paragraph{Quadrature refinement.} The optimizer minimizes an energy that is integrated numerically on a finite grid. If the map distorts the coordinates too strongly, the metric and the density vary appreciably between neighboring grid points, and the numerical integral no longer represents the energy of the orbitals. The optimizer can then lower the computed energy by increasing the integration error instead of improving the orbitals. Refinement tests for this. We hold the map and the orbital coefficients fixed and evaluate the energy again on denser quadrature grids. The orbitals are the same functions as before, so any change comes from the integration alone. If the change is small, the integration is converged, and the remaining difference from Elk measures the basis. A large change is a warning for two reasons. First, the computed energy is no longer an upper bound to the ground-state energy and can even fall below the reference, so a low value does not indicate an accurate basis. Second, the map was optimized for a quantity that is not the energy, and it need not be a good map even when its energy is later integrated accurately.

\paragraph{Excessive compression.} We compare three maps with point nuclei at $\Gamma$: the general vector field of Gygi, a vector field projected onto the space group in the spirit of Hamann \citep{gygi93_elect_struc_calcul_adapt_coord,hamann95_adapt_curvil_coord}, and the symmetric potential map, which has the symmetry built in. We optimize all fields with a line search and hold the nuclei fixed. For the vector fields we vary the strength $\mu$ of Gygi's shear energy or impose the compression limit directly. Table~\ref{tab:elastic} gives the electronic energy error relative to Elk after refinement and the change from the original quadrature. Both energies exclude the shear penalty.

\begin{table*}[!tb]\centering\small
\caption{Refined energy error relative to Elk and change on finer quadrature at fixed map and orbitals (meV/atom).}
\label{tab:elastic}
\setlength{\tabcolsep}{4pt}
\begin{tabular}{@{}lllrrrr@{}}\toprule
 & & & \multicolumn{2}{c}{Diamond, $N=20$} & \multicolumn{2}{c}{3C-SiC, $N=24$}\\
\cmidrule(lr){4-5}\cmidrule(lr){6-7}
Map & Deformation control & Init & \shortstack[r]{Refined\\\vphantom{$-$ Original}error} & \shortstack[r]{Refined\\$-$ Original} & \shortstack[r]{Refined\\\vphantom{$-$ Original}error} & \shortstack[r]{Refined\\$-$ Original}\\\midrule
General vector & $\mu=0$ & Identity & $14.0$ & $0.1$ & $4608.1^{a}$ & $9879.5^{a}$\\
& $0.272$ & Identity & $248.3$ & $329.5$ & $2832.7$ & $4284.2$\\
& $2.72$ & Identity & $4866.1^{a}$ & $6820.8^{a}$ & $1695.9$ & $2590.1$\\
& $27.2$ & Identity & $251.4$ & $0.5$ & $1028.7$ & $138.9$\\
& $272$ & Identity & $1892.5$ & $0.0$ & $5241.1$ & $83.3$\\
& $\lambda_{\min}\ge 0.03$ & Identity & $1404.2$ & $3704.9$ & $14381.3$ & $31599.2$\\
& $\lambda_{\min}\ge 0.03$ & Random & $1876.7$ & $4404.4$ & $11010.2$ & $20222.6$\\\midrule
Symmetric vector & $\mu=0^{b}$ & Identity & $24.7$ & $0.1$ & $192.8$ & $250.0$\\
& $2.72^{b}$ & Identity & $84.3$ & $0.0$ & $269.8$ & $3.2$\\
& $\lambda_{\min}\ge 0.03$ & Identity & $24.8$ & $0.1$ & $47.2$ & $7.1$\\
& $\lambda_{\min}\ge 0.03$ & Random & $24.8$ & $0.1$ & $47.1$ & $7.1$\\\midrule
Symmetric potential & $\lambda_{\min}\ge 0.03$ & Identity & $30.5$ & $0.1$ & $71.4$ & $7.8$\\
& $\lambda_{\min}\ge 0.03$ & Random & $30.5$ & $0.1$ & $70.8$ & $7.4$\\\midrule
\multicolumn{7}{@{}l}{Flow map with 24 parameters in total, layers $\times$ parameters per layer$^{c}$}\\
$1\times24$ & $\lambda_{\min}\ge 0.03$ & Widened & $6.7$ & $1.2$ & $40.0$ & $18.6$\\
$2\times12$ & $\lambda_{\min}\ge 0.03$ & Stacked & $4.1$ & $1.7$ & $35.1$ & $15.1$\\
$4\times6$ & $\lambda_{\min}\ge 0.03$ & Stacked & $2.9$ & $0.2$ & $30.1$ & $5.6$\\
\bottomrule\end{tabular}
\par\smallskip\begin{minipage}{.97\linewidth}\footnotesize
Shear strengths are in meV/bohr$^3$. The compression limit is imposed without a shear penalty.
$^{a}$The final SCF did not converge. These values diagnose the failure.
$^{b}$The step size was capped at $0.005$ per coefficient.
$^{c}$All maps start from an optimized single layer. Widening adds Fourier modes with zero coefficients, and stacking adds layers that start as the identity. The coordinate cutoffs for $1\times24$, $2\times12$ and $4\times6$ are 30, 16 and 9\,Ha in diamond and 11, 6 and 3.3\,Ha in 3C-SiC. All of them except $4\times6$ in 3C-SiC used the full number of optimizer steps.
\end{minipage}
\end{table*}

Without symmetry, neither a shear penalty nor the compression limit gives a reliable map. In diamond the general field without any control reaches a low energy, but the same setting fails in 3C-SiC. For the general vector field, the change can exceed the refined error, indicating that the original energy fell below Elk. With the compression limit this happens from both starts in both solids. The strongest shear penalty leaves large energy errors in both solids despite smaller quadrature changes.

With symmetry, a shear penalty still gives larger errors than the compression limit in both solids. Symmetry alone does not ensure accurate integration. In 3C-SiC the symmetric vector field without a penalty passes the invertibility check, yet the change on refinement exceeds the refined error. A shear penalty with the same step limit reduces this change. With the compression limit, the symmetric vector field and the symmetric potential map both give quadrature changes well below their refined errors from either start. Without composition the symmetric vector field reaches lower refined energies in both solids, while the symmetric potential map needs fewer coefficients (Section~\ref{sec:params}). Invertibility alone does not guarantee quadrature accuracy (Appendix~\ref{app:certif}).

\paragraph{Compression limit.} The compression needed near the nuclei depends on the solid (Table~\ref{tab:limit}). Diamond and c-BN reach the energy target even with $\lambda_0=0.05$. At this limit 3C-SiC and silicon remain above the target on every grid shown, and MgO reaches it only on the finest grid. Reducing the limit to $0.03$ allows all five solids to reach the target. At $0.01$ the errors of 3C-SiC, MgO and silicon fall further on all but the coarsest grid shown. Without a positive limit the errors on finer grids change little, because the energy alone keeps $\lambda_{\min}$ close to $0.01$ or above. On the coarsest grid shown, however, the calculations for MgO and silicon fail, because the initial fit to free atoms gives a nearly singular map. We therefore use $\lambda_0=0.01$ for solids with point nuclei.

\begin{table}[!tbp]\centering\small
\caption{Energy error (meV/atom) of four-layer flow maps on the $10^3$ mesh for different compression limits.}
\label{tab:limit}
\setlength{\tabcolsep}{3.2pt}
\begin{tabular}{@{}lrrrrrrrr@{}}\toprule
 & \multicolumn{4}{c}{$\lambda_{\min}\ge 0.05$} & \multicolumn{4}{c}{$\lambda_{\min}\ge 0.03$}\\
\cmidrule(lr){2-5}\cmidrule(lr){6-9}
$N$ & $16$ & $20$ & $24$ & $32$ & $16$ & $20$ & $24$ & $32$\\\midrule
Diamond & $137$ & $5.9$ & $1.6$ & $0.69$ & $137$ & $6.5$ & $0.79$ & $0.33$\\
c-BN & $134$ & $6.4$ & $2.3$ & $1.3$ & $131$ & $6.0$ & $1.3$ & $0.26$\\
3C-SiC & $1562$ & $473$ & $198$ & $58.8$ & $1082$ & $121$ & $23.8$ & $7.5$\\
MgO & $766$ & $162$ & $70.4$ & $21.1$ & $727$ & $32.0$ & $9.0$ & $5.3$\\
Silicon & -- & $1789$ & $770$ & $277$ & -- & $907$ & $231$ & $35.3$\\\midrule
 & \multicolumn{4}{c}{$\lambda_{\min}\ge 0.01$} & \multicolumn{4}{c}{$\lambda_{\min}\ge 0$}\\
\cmidrule(lr){2-5}\cmidrule(lr){6-9}
$N$ & $16$ & $20$ & $24$ & $32$ & $16$ & $20$ & $24$ & $32$\\\midrule
Diamond & $137$ & $6.5$ & $0.60$ & $0.46$ & $137$ & $6.5$ & $0.60$ & $0.46$\\
c-BN & $139$ & $5.6$ & $0.73$ & $0.34$ & $139$ & $5.6$ & $0.73$ & $0.34$\\
3C-SiC & $1157$ & $95.9$ & $3.8$ & $1.3$ & $1125$ & $95.9$ & $3.9$ & $1.2$\\
MgO & $810$ & $24.5$ & $1.4$ & $0.90$ & fails$^{a}$ & $23.9$ & $1.4$ & $0.90$\\
Silicon & -- & $952$ & $135$ & $4.2$ & -- & fails$^{a}$ & $119$ & $3.3$\\
\bottomrule\end{tabular}
\par\smallskip\begin{minipage}{.98\linewidth}\footnotesize
The states are converged on a $3N$ product grid here and a $5N$ grid in Figure~\ref{fig:convergence}. Both use $6N$ quadrature for the final energy.\\
$^{a}$The fit to free atoms gives a nearly singular map and the crystal calculation fails.
\end{minipage}
\end{table}

\subsection{Parameter efficiency} \label{sec:params}

A vector field carries three complex coefficients for every reciprocal vector, a scalar potential only one. Projection onto the crystal space group removes most coefficients of the vector field, and the gradient of an invariant potential enforces the same symmetry with still fewer (Table~\ref{tab:symmetry}). At the same coordinate cutoff and compression limit on a fine grid, the symmetric potential map reaches errors comparable to those of the symmetric vector field in all five solids. The coefficients that it omits describe displacements that do not change the local volume to first order (Section~\ref{sec:baselines}). On coarser grids the vector field, which contains the symmetric potential map as a special case, can reach a lower energy than a single symmetric potential map (Table~\ref{tab:elastic}). Composing several layers into a flow map then lowers the error below that of the vector field.

\begin{table}[!tb]\centering\small
\caption{Symmetric vector field and symmetric potential map at the same $E_c=9$\,Ha, $\lambda_{\min}\ge 0.05$ and $N=48$: real coefficients per map, refined energy error at $\Gamma$ (meV/atom) and certified lower bound on $\lambda_{\min}$ of the potential map.}
\label{tab:symmetry}
\setlength{\tabcolsep}{3pt}
\begin{tabular}{@{}lrrrrrr@{}}\toprule
 & \multicolumn{3}{c}{Coefficients} & \multicolumn{2}{c}{Energy error} & \\
\cmidrule(lr){2-4}\cmidrule(lr){5-6}
System & General & Symm. & Pot. & Symm. & Pot. & $\lambda_{\min}$\\\midrule
Diamond & 336 & 9 & 6 & $0.60$ & $0.51$ & $0.0495$\\
c-BN & 336 & 19 & 12 & $0.75$ & $0.34$ & $0.0495$\\
3C-SiC & 504 & 29 & 18 & $19.6$ & $18.9$ & $0.0495$\\
MgO & 504 & 16 & 11 & $7.18$ & $7.22$ & $0.0495$\\
Silicon & 1014 & 27 & 16 & $73.6$ & $68.9$ & $0.0401$\\
\bottomrule\end{tabular}
\par\smallskip{\footnotesize General and Symm.\ denote the vector field before and after projection onto the space group, and Pot.\ the symmetric potential map. General counts precede the constraints on displacements at the nuclei.}
\end{table}

\section{Discussion}

\paragraph{Comparison with other basis sets.} Basis sets for solids make different choices, and each of them suits certain problems. One choice is between local and global functions. Atom-centered orbitals \citep{blum09_ab_initio_molec_simul_numer} spend no functions on vacuum, which suits molecules, surfaces and open structures. Plane waves are orthonormal and converge with a single cutoff, which suits dense solids. Another choice is whether to freeze the core electrons, as pseudopotentials and projector-augmented waves \citep{kresse99_from_ultras_pseud_to_projec} usually do. This is efficient when only the valence electrons matter. FP-LAPW, the method of Elk, treats all electrons, with numerical radial functions inside muffin-tin spheres and plane waves between them. FDPW can treat all electrons with one set of smooth functions for the whole cell. We therefore expect it to be most useful for dense solids in which the core electrons have to be described explicitly.

\paragraph{Setup of a calculation.} An FP-LAPW calculation depends on muffin-tin radii, linearization energies, angular-momentum cutoffs, local orbitals and a radial solver inside the spheres, which runs again whenever the potential changes (Appendix~\ref{app:hyper}). The spheres must not overlap, and the smallest one determines the plane-wave cutoff of the whole cell. FDPW needs none of this. The same compression limit serves all five solids with point nuclei, which leaves the orbital cutoff and the depth and width of the flow map. Depth and width play the role of a plane-wave cutoff. A further layer with zero coefficients is the identity, and a larger coordinate cutoff only adds stars, so a larger map contains every smaller one and its lowest energy cannot be higher. Convergence is therefore systematic in all three parameters.

\paragraph{Limitations.} As a global basis, FDPW spends functions on vacuum. Heavier nuclei need larger orbital grids, and with lower symmetry the map has more parameters. The comparisons here concern basis size at fixed geometry. Larger cells, metals and ionic forces remain to be tested.

\section{Conclusion}

Flow distorted plane waves converge the all-electron energies and bands of the five solids on much coarser grids than uniform plane waves. With pseudopotentials the acceleration is smaller, because these already smooth the tight core region to a certain extent. It remains useful in solids where plane waves converge slowly. The coordinates can be calculated at $\Gamma$ and reused at denser sampling. On the same grid the energy errors are smaller than with the maps of previous distorted-plane-wave methods, mainly because layers can be composed. Built-in symmetry and an explicit compression limit make the optimization more robust than the distortion penalty of those methods, and refining the quadrature distinguishes genuine energy gains from excessive compression. The scalar potential reaches this with fewer parameters than a vector field. FDPW might also enable more accurate all-electron calculations of excitations with the $GW$ approximation and the Bethe--Salpeter equation. These methods need many empty states, which FP-LAPW describes accurately only with additional local orbitals \citep{friedrich06_elimin_linear_error_gw,jiang16_gw_linear_augmen_plane_waves}. FDPW has no linearization energies, and its empty states converge with the orbital cutoff.

\FloatBarrier

\section*{Data and code availability}
We will release the code as open source, together with the input files, the optimized map parameters and the data behind every table and figure at \url{https://github.com/zekun-shi/fdpw}.

\section*{Acknowledgments}
This work was supported by the Air Force Office of Scientific Research under award number FA2386-24-1-4011, by the Singapore Ministry of Education Academic Research Fund Tier 1 (Award No.\ T1 251RES2509) and by the Singapore Ministry of Education Academic Research Fund Tier 2 (Award No.\ MOE-T2EP20225-0012).

Large language models were used for coding and proofreading. The authors take full responsibility for the content.

\FloatBarrier
\ifdefined\mciteCiteA
\setlength{\bibsep}{5pt plus 1pt minus 1pt}
\nocite{slater30_atomic_shield_const,white94_implem_gradien_correc_exchan_correl,hamann96_gener_gradien_funct_adapt_curvil_coord,abrahams71_rutile,hill83_stishovite,ross90_stishovite,schlipf15_optim_algor_gener_oncv_pseud,hamann13_optim_norm_conser_vander_pseud,hamann97_adapt_coord_elect_struc_bands}
\fi
\bibliography{local-bib}

\clearpage
\appendix
\section*{Appendix}

\section{Operator pullbacks} \label{app:pullback}

Let $j=\det J>0$ and $g=J^\top J$. A physical orbital is represented by the half-density $u(\bm\xi)=j^{1/2}\psi(f(\bm\xi))$. This transformation preserves its norm and makes the Fourier coefficients orthonormal under the uniform parameter-space measure. A local potential contributes
\begin{equation}
 \langle u|V|u\rangle=\int_\Omega |u|^2 V(f(\bm\xi))\,\dd^3\xi.
 \label{eq:local-rule}
\end{equation}
Define $A_\alpha=\tfrac12\partial_\alpha\log j$ and, after extracting the Bloch phase, $D_\alpha=\partial_\alpha+\I k_\alpha-A_\alpha$. Integration by parts gives the kinetic quadratic form
\begin{equation}
 T=\frac12\int_\Omega (D_\alpha u)^*g^{\alpha\beta}D_\beta u\,\dd^3\xi.
 \label{eq:kinetic}
\end{equation}
Spectral derivatives are taken on the orbital representation and the products are integrated on the refined grid. The inverse metric is generally not band limited even when the displacement is.

The Hartree potential follows from the pulled-back Poisson equation (Appendix~\ref{app:poisson}). The nuclear potential uses a consistent continuum gauge. The total energy also contains the electron--nuclear term, PBE exchange--correlation, and the Ewald nuclear repulsion. For a norm-conserving pseudopotential, nonlocal projector overlaps acquire the same half-density weight and are evaluated on the mapped grid.

\section{Poisson equation} \label{app:poisson}

\paragraph{Equation.} For a physical density $\rho$ and physical cell volume $\mathcal{V}$, let $\bar\rho=\mathcal{V}^{-1}\int\rho\,\dd^3r$. The Hartree potential solves
\begin{equation}
 -\partial_\alpha(jg^{\alpha\beta}\partial_\beta V_H)
 =4\pi j(\rho-\bar\rho).
 \label{eq:poisson}
\end{equation}
The neutralizing background $\bar\rho$ is uniform in physical space. In parameter coordinates it is weighted by $j$; subtracting a constant from $j\rho$ would represent a different background.

A periodic Poisson equation has a solution only if its source integrates to zero, and the solution is unique up to a constant. For uniform plane waves both statements concern the $\vb{G}=0$ coefficient alone. The same holds here for every map. The left side of Eq.~\eqref{eq:poisson} is a divergence in parameter space, so its zeroth Fourier coefficient vanishes, and a constant $V_H$ is itself the zeroth Fourier mode. We therefore set this coefficient to zero, as in a plane-wave code.

\paragraph{Variational form.} Equation~\eqref{eq:poisson} is the stationarity condition of
\begin{equation}
 F[V]=\int_\Omega\Big[\frac{1}{8\pi}\,jg^{\alpha\beta}\partial_\alpha V\,\partial_\beta V-j(\rho-\bar\rho)V\Big]\dd^3\xi .
 \label{eq:poisson-functional}
\end{equation}
Since $j>0$ and $g^{-1}$ is positive definite, $F$ is convex, and its minimum gives the Hartree energy,
\begin{equation}
 E_H=-\min_V F[V]=\frac12\int_\Omega j(\rho-\bar\rho)V_H\,\dd^3\xi,
\end{equation}
which is unchanged by a constant shift of $V_H$.

\paragraph{Discrete solve.} We represent $V_H$ by its Fourier coefficients on the product grid, without the Nyquist planes. To apply the operator, we differentiate in reciprocal space, multiply by $jg^{\alpha\beta}$ on the grid, and take the divergence in reciprocal space. Each application costs three inverse and three forward FFTs, and the matrix is never formed. The operator is symmetric and positive on real functions with zero mean, so conjugate gradients apply. The preconditioner follows the local compression of the grid. With the factor
\begin{equation}
 s(\bm\xi)=\Big[\tfrac13\,j\,g^{\alpha\beta}\,(J_T^{\top}J_T)_{\alpha\beta}\Big]^{-1/2}
\end{equation}
we multiply the residual by $s$ on the grid, divide its Fourier coefficients by $\norm{\vb{G}_{\vb{n}}}^2$, with $\vb{G}_{\vb{n}}$ the physical reciprocal vectors, and multiply by $s$ again. On an undistorted grid this is the exact inverse, and the solution is the plane-wave formula $4\pi\rho_{\vb{n}}/\norm{\vb{G}_{\vb{n}}}^2$ for $\vb{n}\neq 0$. We start from the potential of the previous SCF iteration. The conjugate gradients run in single precision and calculate corrections to the potential. After each correction the residual is evaluated in double precision, and the solve ends when it is small enough relative to the source.

\paragraph{Approximate solves during the SCF.} Far from self-consistency the density changes from one iteration to the next, and an accurate potential for each intermediate density is wasted work. Inside the SCF we therefore stop the conjugate gradients once the relative residual falls below one tenth of the density residual of the previous iteration. This tolerance is at most $10^{-2}$ and at least $10^{-10}$. The Hartree energy is evaluated in the variational form of Eq.~\eqref{eq:poisson-functional}, so its error is of second order in the error of $V_H$. The derivative with respect to the map is of first order in this error. Before we evaluate it, we therefore solve the equation once more for the converged density, to a relative residual of $3\times10^{-6}$.

\paragraph{Derivative with respect to the map.} At fixed cell volume and orbital coefficients the product $j\rho=\sum_{n\vb{k}}w_{\vb{k}}\,o_{n\vb{k}}\,|u_{n\vb{k}}|^2$ does not depend on the map. Because $V_H$ minimizes $F$, its own response does not contribute, and the derivative of $E_H$ is the explicit derivative of $-F$,
\begin{equation}
 \frac{\partial E_H}{\partial\theta}=-\int_\Omega\Big[\frac{1}{8\pi}\frac{\partial(jg^{\alpha\beta})}{\partial\theta}\,\partial_\alpha V_H\,\partial_\beta V_H+\bar\rho\,\frac{\partial j}{\partial\theta}\,V_H\Big]\dd^3\xi .
 \label{eq:poisson-gradient}
\end{equation}
The second term comes from the physical background. No derivative of the iterative solve is needed. In the code we differentiate the quadrature sum of $-F$ and hold only the converged potential and the orbital coefficients fixed.

\paragraph{Electron--nucleus energy.} The nuclear potential $V_{\rm ext}$ diverges at the nuclei. We evaluate it by an Ewald split and divide the integral of $j\rho V_{\rm ext}$ with a smooth partition of unity in the undistorted coordinates. Around each nucleus we integrate in spherical coordinates, whose volume element cancels the divergence. The remainder is smooth and is sampled on a uniform grid. We project the result onto the Fourier modes that $j\rho$ can contain. The long-range part of the split at the quadrature points and this projection are evaluated by nonuniform FFT (NUFFT) \citep{barnett20_alias_fourier}. $V_{\rm ext}$ then enters the Hamiltonian as a local potential that is computed once per map.

The Ewald width equals the spacing $h$ of the orbital grid. With $d$ the shortest distance between two nuclei, the partition function is one up to a radius $\max(0.08\,d,h)$ around each nucleus, zero beyond $0.45\,d$, and infinitely differentiable everywhere. Along the radius we use Gauss--Legendre points inside the inner radius and a tanh--sinh rule between the two radii. Over the angles we use Gauss--Legendre points in $\cos\vartheta$ and equidistant points in the azimuth. The uniform grid for the remainder has $5N$ points per direction.

\paragraph{Comparison with Devenyi et al.} \citet{gygi93_elect_struc_calcul_adapt_coord} solved the Poisson equation in adaptive coordinates by conjugate gradients. For all electrons, \citet{devenyi94_adapt_rieman_metric_all_elect} minimized Eq.~\eqref{eq:poisson-functional} with the same uniform background. Our Hartree solve rests on the same principle, and Table~\ref{tab:devenyi} lists the differences. Devenyi et al.\ expand the potential in the orbital basis, which contains the factor $j^{-1/2}$. A constant potential then spreads over many coefficients that change with the map. Their minimization starts orthogonal to it, and the gradient steps preserve this. We expand the potential itself in Fourier modes, which keeps the constant in one coefficient. They also avoid the nuclear divergence by evaluating the smooth potential of the electrons at the nuclei. In the gauge of zero average over the physical cell this gives $-\sum_a Z_a V_H(\vb{R}_a)$, which in the continuum equals the integral of the density against $V_{\rm ext}$. We integrate $V_{\rm ext}$ directly, so its quadrature can be refined independently of the Poisson solve. Finally, their map minimizes a model energy that attracts the grid points to the ions, whereas ours minimizes the total energy and needs Eq.~\eqref{eq:poisson-gradient}.

\begin{table*}[!tb]\centering\small
\caption{Electrostatics and map in \citet{devenyi94_adapt_rieman_metric_all_elect} and in this work.}
\label{tab:devenyi}
\setlength{\tabcolsep}{5pt}
\begin{tabular}{@{}l>{\raggedright\arraybackslash}p{.34\linewidth}>{\raggedright\arraybackslash}p{.36\linewidth}@{}}\toprule
 & Devenyi et al. & FDPW\\\midrule
Hartree potential & Minimizer of Eq.~\eqref{eq:poisson-functional} & Minimizer of Eq.~\eqref{eq:poisson-functional}\\
Neutralizing background & Uniform in physical space & Uniform in physical space\\
Potential expanded in & Orbital basis, with $j^{-1/2}$ & Fourier modes, without $j^{-1/2}$\\
Solver & Minimization along gradient directions & PCG with local-metric preconditioner\\
Electron--nucleus energy & Potential of the electrons at the nuclei & Integral of the density against $V_{\rm ext}$\\
Map & Minimizer of a model energy (attraction to the ions, springs) & Minimizer of the total energy under a compression limit\\
Test & Diamond at $\Gamma$, $16^3$ grid, several maps & Five solids, $10^3$ mesh, series in $N$\\
\bottomrule\end{tabular}\end{table*}

\section{GGA differentiation} \label{app:gga}

The extra quantity required by a generalized-gradient functional is the physical density gradient, obtained through the metric:
\begin{align}
 \sigma&=(\nabla_{\bm\xi}\rho)^\top g^{-1}(\nabla_{\bm\xi}\rho),\\
 E_{\rm xc}&=\int_\Omega \varepsilon(\rho,\sigma)j\,\dd^3\xi.
 \label{eq:gga-sigma}
\end{align}
The density follows from $j\rho$, which is a finite Fourier series. We therefore obtain $\nabla_{\bm\xi}\rho$ from the exact gradients of $j\rho$ and of $j$ by the product rule. Differentiating this discrete expression with respect to the density gives the exchange--correlation operator, following the discrete-variation prescription of \citet{white94_implem_gradien_correc_exchan_correl}. Differentiating with respect to the map includes the derivatives of the metric and of the Jacobian determinant. They supply the coordinate corrections of a curvilinear GGA operator \citep{hamann96_gener_gradien_funct_adapt_curvil_coord}.

\section{Symmetry and the vector fields} \label{app:sym} \label{app:fourier}

\begin{table*}[!tb]\centering\small
\caption{Coordinate maps in Gygi and Hamann \citep{gygi93_elect_struc_calcul_adapt_coord,hamann95_adapt_curvil_coord,hamann95_band_struc_adapt_curvil_coord,hamann96_gener_gradien_funct_adapt_curvil_coord,hamann01_compar_global_local_adapt_coord} and in this work.}
\label{tab:fourier}
\setlength{\tabcolsep}{5pt}
\begin{tabular}{lll}\toprule
 & Gygi and Hamann & FDPW\\\midrule
Displacement & Vector field, Eq.~\eqref{eq:hamann-map} & Gradient of a potential, Eq.~\eqref{eq:iplayer}\\
Crystal symmetry & Forces symmetrized (Hamann) & Built into the parameters\\
Deformation control & Shear elastic energy & Compression limit\\
Layers & One & One or more\\
Map optimization & Steepest descent, fictitious dynamics & Sequential quadratic programming\\
Nuclei & Norm-conserving pseudopotentials & Point nuclei or pseudopotentials\\
Coordinate cutoff & $1$--$10$\,Ha & $3.3$--$30$\,Ha\\
\bottomrule\end{tabular}\end{table*}
In fractional row coordinates $\vb{u}$, a space-group operation is $\vb{u}\mapsto\vb{u}W+\vb{t}$. Equivariance requires
\begin{equation}
 d(\vb{u}W+\vb{t})=d(\vb{u})W.
 \label{eq:equivar}
\end{equation}
Averaging scalar Fourier modes over the group, including the nonsymmorphic phases, gives invariant stars. Complex-conjugate pairs give real functions; vanishing averages are removed and the remaining functions are orthonormalized. Taking their gradient with the lattice metric produces an equivariant displacement. Composition preserves the equivariance relation.

For the vector field of Eq.~\eqref{eq:hamann-map}, inserting $\bm\xi=2\pi\vb{u}$ in Eq.~\eqref{eq:equivar} and comparing Fourier modes ties the coefficients of each orbit of reciprocal vectors,
\begin{equation}
 \vb{c}_{\vb{n}W^\top}W=e^{2\pi\I\,\vb{n}\cdot\vb{t}}\,\vb{c}_{\vb{n}}.
 \label{eq:hamann-sym}
\end{equation}
Projection onto this subspace enforces crystal symmetry. Its rank gives the number of independent parameters.

Exact finite-basis little-group symmetry requires an equivariant map and a reciprocal-space set closed under $\vb{G}\mapsto R(\vb{k}+\vb{G})-\vb{k}$ for every operation that leaves $\vb{k}$ invariant modulo a reciprocal vector. For the bands of Figure~\ref{fig:bandalign} we retain the vectors whose complete little-group orbit lies inside the available sphere. At finite quadrature resolution, the discrete GGA potential can still split symmetry-related levels.

\section{Invertibility and quadrature} \label{app:guarantees} \label{app:nf} \label{app:certif} \label{app:variational}

\paragraph{One layer.} The deformation $\vb{F}=I+\nabla_{\vb{x}}\nabla_{\vb{x}}\varphi$ of one symmetric potential map has the same eigenvalues as the symmetric matrix
\begin{equation}
 S(\bm\xi)=I+B^{1/2}\nabla\nabla\varphi(\bm\xi)B^{1/2},
 \label{eq:S}
\end{equation}
with derivatives in $\bm\xi$. Uniform positive definiteness makes the lifted map strongly monotone and locally invertible. Its periodic displacement gives degree one on the torus, so the map is globally invertible. Since the Hessian depends linearly on the star coefficients, requiring $S(\bm\xi)\succeq\delta I$ at every point is a convex constraint for a single layer.

A sufficient, more restrictive construction bounds each star's metric Hessian by $\kappa_s$ and imposes
\begin{equation}
 \sum_s|\theta_s|\kappa_s\le1-\delta,\qquad 0<\delta<1.
 \label{eq:cap}
\end{equation}
This controls the displacement-Jacobian norm everywhere and yields a contractive fixed-point inverse. The compression limit used by the reported maps permits additional deformations.

\paragraph{Constraint gradients.} Let $\vb{v}$ be the normalized eigenvector of $\vb{F}$ that belongs to $\lambda_{\min}$. For one layer, and as long as this eigenvalue is not degenerate, first-order perturbation theory gives
\begin{equation}
 \frac{\partial\lambda_{\min}}{\partial\theta_s}=\vb{v}^{\top}\frac{\partial\vb{F}}{\partial\theta_s}\vb{v}.
 \label{eq:limit-grad}
\end{equation}
Since $\lambda_{\min}\le\vb{z}^{\top}\vb{F}\vb{z}$ for every unit vector $\vb{z}$, the function is concave in $\bm\theta$, and its linearization can only overestimate it. This is why a trial step can cross the limit. For a composition or a vector field we use $\lambda_{\min}=\norm{\vb{F}\vb{v}}$, with $\vb{v}$ the corresponding right singular vector. If this singular value is positive and not degenerate, the same argument gives $\partial\lambda_{\min}/\partial\theta_s=(\vb{F}\vb{v})\cdot(\partial\vb{F}/\partial\theta_s)\vb{v}/\lambda_{\min}$. Near a nucleus on a high-symmetry site the eigenvalues often coincide, and a single eigenvector no longer describes how they split. We then impose the constraint for a set of directions $\vb{z}$, namely every eigenvector of $\vb{F}$ for one layer, or right singular vector for a composition, whose value is close to the limit, and several combinations of each pair. Each direction enters with its own value and derivative, from $\vb{z}^{\top}\vb{F}\vb{z}\ge\lambda_0$ for one layer and $\norm{\vb{F}\vb{z}}\ge\lambda_0$ for a composition. The linearized problem contains up to 32 grid points with $\lambda_{\min}\le\lambda_0+0.02$, one per symmetry orbit. Half of them are the lowest local minima of $\lambda_{\min}$, the others the lowest remaining points.

\paragraph{Correction of a trial map.} Let the trial map $\bm\theta$ violate the limit, and let $c_p=\norm{\vb{F}\vb{z}}-\lambda_0$ be the constraints of the last paragraph at this map, for its own lowest points and directions. We change the coefficients by the solution of
\begin{equation}
 \min_{\bm\Delta}\ \tfrac12\,\bm\Delta^{\top}\vb{M}_t\,\bm\Delta\quad\text{subject to}\quad c_p+\frac{\partial c_p}{\partial\bm\theta}\cdot\bm\Delta\ge10^{-9},
 \label{eq:limit-correct}
\end{equation}
with $\vb{M}_t$ the matrix that determined the step, including the shift for the trust radius (Appendix~\ref{app:optim}). The correction therefore raises the energy as little as possible. The small margin keeps rounding from placing a map below the limit. We repeat this with the points that are then the lowest, at most six times. If the limit still does not hold, the trial is discarded and the trust radius reduced.

\paragraph{Bound between grid points.} Let $S(\bm\xi)=\sum_{\vb{n}}\hat S_{\vb{n}}e^{\I\vb{n}\cdot\bm\xi}$ be the finite Fourier series of Eq.~\eqref{eq:S}, and consider a cubic cell of half-width $r$ around $\bm\xi_c$. A Taylor expansion about $\bm\xi_c$ and Weyl's inequality for symmetric matrices give, everywhere in the cell,
\begin{equation}
 \lambda_{\min}(\bm\xi)\ge\lambda_{\min}(\bm\xi_c)-r\,G(\bm\xi_c)-\frac{r^2}{2}\sum_{\vb{n}}\norm{\vb{n}}_1^2\,\norm{\hat S_{\vb{n}}}_2,
 \label{eq:cover}
\end{equation}
where $G(\bm\xi_c)$ is the largest Frobenius norm of $\sum_k\pm\partial_kS(\bm\xi_c)$ over all choices of signs. We start from a uniform grid of cells and split those whose bound is not positive or lies more than $1\%$ below the smallest value of $\lambda_{\min}$ found at any cell center. If the bound is positive in all cells, the layer is invertible, and the smallest bound is a certified lower bound on its $\lambda_{\min}$. A layer for which a nonpositive bound remains is not certified. For the symmetric vector field, determinant or singular-value bounds establish admissibility without a symmetric Jacobian.

\paragraph{Composition.} Bijectivity, equivariance and the sum of layer log determinants survive composition. Curl freedom generally does not. A composed map is therefore certified by applying the covering calculation to each layer separately. The inverse metric $g^{-1}$, the transformed Coulomb potential and the exchange--correlation integrand are not band limited, so quadrature accuracy is audited separately (Appendix~\ref{app:hyper}).

We evaluate Gygi's shear penalty as $\mu\int_{\rm cell}\operatorname{tr}(g_{\rm cart}^{-1})\,\dd^3x$, with the metric referred to the undistorted Cartesian cell. In Table~\ref{tab:elastic}, the random initial displacement has root-mean-square amplitude $0.02$\,bohr.

\section{Map optimization} \label{app:optim}

\paragraph{Start from free atoms.} Let $\phi_i$ be the orbitals of the free atoms and $o_i$ their occupations. We use Slater orbitals with the exponents of \citet{slater30_atomic_shield_const}, orthonormalized within each atom. As half-densities they are $u_i(\bm\xi)=j^{1/2}\phi_i(f(\bm\xi))$. The part of them that the basis cannot represent has the kinetic energy
\begin{equation}
 S(\bm\theta)=\sum_i o_i\,\min_{y}\frac{T[u_i-y]}{\langle u_i|u_i\rangle},
 \label{eq:atoms}
\end{equation}
where $T$ is the quadratic form of Eq.~\eqref{eq:kinetic} and $y$ runs over the functions of the basis. The first map minimizes $S$ under the compression limit, first over the coefficients of the first layer and then over all of them. An evaluation of $S$ and its derivative takes a few FFTs and no self-consistent calculation. Intermediate maps of this stage may lie up to $0.002$ below the limit, the final one may not.

\paragraph{Model of the second derivatives.} With the physical orbitals held fixed, a change of $\theta_j$ changes the half-densities by
\begin{equation}
 \delta_ju=\big(\vb{v}_j\cdot\nabla+\tfrac12\nabla\cdot\vb{v}_j\big)u,\qquad \vb{v}_j=J^{-1}\frac{\partial f}{\partial\theta_j}.
\end{equation}
The orbital coefficients can take up the part of $\delta_ju$ that lies in the basis. The rest, $Q\,\delta_ju$ with the projector $Q$ onto the functions outside the basis, is lost and costs its kinetic energy. This gives the Gauss--Newton matrix
\begin{equation}
 K_{jk}=2\sum_i o_i\,{\rm Re}\,T[Q\,\delta_ju_i,Q\,\delta_ku_i],
 \label{eq:gauss-newton}
\end{equation}
with $T[\cdot,\cdot]$ the bilinear form that belongs to $T$. We evaluate it with the orbitals of the free atoms at the current map. A second matrix measures the length of a step,
\begin{equation}
 W_{jk}=G_{\max}^2\,\langle\vb{v}_j\cdot\vb{v}_k\rangle ,
 \label{eq:step-length}
\end{equation}
where the scalar product refers to the undistorted cell, the average is taken over the electrons, and $G_{\max}$ is the radius of the orbital basis. The length $(\bm\delta^{\top}\vb{W}\bm\delta)^{1/2}$ is then the root-mean-square phase by which the step moves the shortest plane wave of the basis. The model $\vb{M}$ in Eq.~\eqref{eq:limit-step} is $\vb{K}$ plus a small multiple of $\vb{W}$, corrected by damped BFGS updates from up to 40 previous steps. The differences of gradients in these updates include the active constraints with their multipliers.

\paragraph{Steps.} The trust radius bounds the length of a step. If it is reached, a multiple of $\vb{W}$ is added to $\vb{M}$ until the solution of Eq.~\eqref{eq:limit-step} has the right length. The SCF of a trial map is converged to one tenth of the decrease that the model predicts. The trial is accepted if the energy decreases by a sufficient fraction of the decrease that the gradient predicts, and the trust radius then grows or shrinks according to the agreement between model and energy.

\section{Analytical map} \label{app:analytical}

The target grid density of the analytical map is
\begin{equation}
  w(\vb{r})=\sum_{\vb{L}}\sum_a Z_a\,e^{-\norm{\vb{r}-\vb{R}_a-\vb{L}}^2/2\sigma^2},
  \label{eq:analytical-weight}
\end{equation}
with $\vb{L}$ the lattice vectors. To first order in the displacement, distributing the grid points according to $w$ gives the Poisson equation $\nabla\cdot(\vb{B}\nabla\varphi)\propto-(w-\bar w)$, where $\bar w$ is the cell average. Its solution, truncated at $E_c$, is
\begin{equation}
\begin{split}
  \varphi(\bm\xi)&=\lambda\sum_{\vb{n}}\gamma_{\vb{n}}\sum_a Z_a\cos\!\big(\vb{n}\cdot\bm\xi-\vb{G}_{\vb{n}}\cdot\vb{R}_a\big),\\
  \gamma_{\vb{n}}&=\frac{e^{-\sigma^2\norm{\vb{G}_{\vb{n}}}^2/2}}{\norm{\vb{G}_{\vb{n}}}^2}.
\end{split}
  \label{eq:analytical-phi}
\end{equation}
Inserting $\varphi$ in Eq.~\eqref{eq:iplayer} gives Eq.~\eqref{eq:analytical-map}. Here $\varphi$ is proportional to the periodic electrostatic potential of Gaussian charges $Z_a$. The strength $\lambda$ is set by $\sum_s|\theta_s|\kappa_s=\alpha$, with $\kappa_s$ the curvature bounds of Eq.~\eqref{eq:cap} and $\alpha$ the largest of $6,4,3,2,1,\tfrac12$ for which the map is certified invertible and satisfies $\lambda_{\min}\ge 0.05$ at the sampled points. We test the strengths in descending order for each grid.

\section{Numerical settings and references} \label{app:hyper}

\begin{table}[!tbp]\centering\small
\caption{Flow maps used for the $10^3$ comparison and for the pseudopotential calculations. Every layer has the coordinate cutoff $E_c=9$\,Ha, and every flow map satisfies $\lambda_{\min}\ge 0.01$ with point nuclei and $\lambda_{\min}\ge 0.03$ with pseudopotentials. Vectors denotes the reciprocal vectors within the cutoff.}
\label{tab:flow}
\setlength{\tabcolsep}{3.4pt}
\begin{tabular}{@{}lrrrrl@{}}\toprule
 & & \multicolumn{2}{c}{Parameters} & & \\
\cmidrule(lr){3-4}
System & Vectors & Layer & Map & Layers & Grids $N$\\\midrule
\multicolumn{6}{@{}l}{\emph{All-electron}}\\
Diamond & $112$ & $6$ & $24$ & $4$ & $8$, $12$, $16$, $20$, $24$, $32$\\
c-BN & $112$ & $12$ & $48$ & $4$ & $8$, $12$, $16$, $20$, $24$, $32$\\
3C-SiC & $168$ & $18$ & $72$ & $4$ & $12$, $16$, $20$, $24$, $32$\\
MgO & $168$ & $11$ & $44$ & $4$ & $8$, $12$, $16$, $20$, $24$, $32$\\
Silicon & $338$ & $16$ & $64$ & $4$ & $12$, $20$, $24$, $32$, $40$\\\midrule
\multicolumn{6}{@{}l}{\emph{SG15 pseudopotentials}}\\
Diamond & $112$ & $6$ & $12$ & $2$ & $8$, $12$, $16$, $20$\\
MgO & $168$ & $11$ & $22$ & $2$ & $8$, $12$, $16$, $20$\\
Silicon & $338$ & $16$ & $32$ & $2$ & $8$, $12$, $16$, $20$\\
Rutile TiO$_2$ & $514$ & $46$ & $92$ & $2$ & $8$, $12$, $16$, $20$\\
Stishovite & $414$ & $37$ & $74$ & $2$ & $8$, $12$, $16$, $20$\\
\bottomrule\end{tabular}
\end{table}

\begin{table}[!tbp]\centering\small
\caption{Smallest certified lower bound on $\lambda_{\min}$ among the four layers of each all-electron flow map.}
\label{tab:certificates}
\setlength{\tabcolsep}{4pt}
\begin{tabular}{@{}lrrrrrrr@{}}\toprule
$N$ & $8$ & $12$ & $16$ & $20$ & $24$ & $32$ & $40$\\\midrule
Diamond & $0.502$ & $0.292$ & $0.166$ & $0.058$ & $0.026$ & $0.023$ & --\\
c-BN & $0.364$ & $0.235$ & $0.075$ & $0.025$ & $0.023$ & $0.026$ & --\\
3C-SiC & -- & $0.317$ & $0.251$ & $0.054$ & $0.024$ & $0.017$ & --\\
MgO & $0.194$ & $0.255$ & $0.099$ & $0.022$ & $0.020$ & $0.021$ & --\\
Silicon & -- & $0.162$ & -- & $0.098$ & $0.159$ & $0.026$ & $0.026$\\
\bottomrule\end{tabular}
\end{table}

\begin{table}[!tbp]\centering\small
\caption{Elk mesh refinement for the all-electron solids.}
\label{tab:mesh}
\begin{tabular}{@{}lrr@{}}\toprule
System & $E_{10^3}$ (eV/cell) & $E_{10^3}-E_{8^3}$ (meV/atom)\\\midrule
Diamond & $-2072.58215$ & $-0.367$\\
c-BN & $-2167.62774$ & $-0.121$\\
3C-SiC & $-8911.87820$ & $-0.511$\\
MgO & $-7492.31397$ & $-0.008$\\
Silicon & $-15750.08632$ & $-1.526$\\
\bottomrule\end{tabular}
\par\smallskip\begin{minipage}{.96\linewidth}\footnotesize
We require a mesh change below $2$\,meV/atom in each solid.
\end{minipage}
\end{table}

We selected the density mesh by refining the Elk calculation for all five solids (Table~\ref{tab:mesh}). Silicon is most sensitive to Brillouin-zone sampling. Table~\ref{tab:flow} lists the layers and parameters of the flow maps. Diamond and c-BN have the same number of reciprocal vectors within the cutoff, but c-BN has no inversion symmetry and therefore needs twice as many coefficients. Table~\ref{tab:certificates} lists the certified bounds of the all-electron flow maps (Appendix~\ref{app:certif}).

The cubic lattice constants are $3.5667$\,\AA{} for diamond, $3.6150$\,\AA{} for c-BN, $4.3596$\,\AA{} for 3C-SiC, $4.2100$\,\AA{} for MgO and $5.4310$\,\AA{} for silicon.

The implementation uses JAX on A100 and GB200 GPUs. We use the largest spherical orbital basis within the FFT box and a point-nucleus Ewald treatment. The product grid has $2N$ points per direction for plane waves and $3N$ points for the analytical map and the flow. The Hamiltonian needs only those Fourier components of the metric and the potentials that couple two orbitals. We calculate them on the product grid and apply the Hamiltonian on a grid of $2N$ points per direction. The band calculations use $3N$ points for plane waves and the analytical map ($5N$ at $N=8$ and $12$) and $5N$ points for the flow. The refined grids have $5N$ and $6N$ points. We hold the map and orbital coefficients fixed during refinement to isolate the integration error. We take the last refined energy for the distorted bases and the self-consistent energy for uniform PW. The all-electron silicon series uses $N=12,20,24$ and $32$, and also $N=40$ for the flow.

The density is mixed with a factor of $0.7$ and a history of eight iterations. Its residual is the root-mean-square change of $j\rho$ relative to the mean of $j\rho$. The SCF stops when the energy changes by less than $2.72\times10^{-7}$\,eV and the residual is below $10^{-6}$. LOBPCG is preconditioned by a few conjugate-gradient steps with the Hamiltonian of a grid of $N$ points per direction, on which the metric and the potential are averages over the cells of the grid. The fit to free atoms ends when ten steps lower $S$ by less than $5$\,meV/atom, and the optimization in the crystal ends when ten steps lower the energy by less than $0.1$\,meV/atom.

The maps of Tables~\ref{tab:elastic} and~\ref{tab:symmetry} and those for pseudopotentials were optimized with a limited-memory BFGS model of the second derivatives and a line search, from the identity or the starts given in the tables. Further layers were added to an optimized single layer as the identity. A trial map that violated the limit was scaled back toward the identity. Hartree PCG then stops at a relative residual of $10^{-10}$, or $10^{-8}$ in the evaluations on refined grids, or after 2000 iterations. Inner SCF energy and density tolerances are $2.72\times10^{-7}$\,eV and $10^{-6}$, tightened to $2.72\times10^{-8}$\,eV and $10^{-7}$ for the final SCF. The optimization uses a projected-gradient tolerance of $10^{-3}$ and an energy tolerance of $2.72\times10^{-3}$\,eV.

The ANC calculations use the potential of \citet{gygi23_all_elect_plane_wave_elect_struc_calcul} with $a=2$ for all electrons in our plane-wave code. They use the same basis as the PW calculations and a density grid with $2N$ points per direction. In diamond, c-BN and MgO we verified the total energy at $\Gamma$ against Quantum ESPRESSO 7.4 with the same plane waves.

The non-self-consistent FDPW band calculations inherit the converged state's Hamiltonian, quadrature and map, and the path has 79 points. Appendix~\ref{app:sym} specifies the reciprocal-space set of the band calculations. We use block Davidson with a subspace of four times the block size and up to 400 iterations per point. If any reported band fails to converge, we repeat the solve at that point with twice the subspace and up to 2000 iterations. We check convergence of all four valence and four conduction bands shown.

For MgO, Elk reports nine occupied bands and FDPW ten. The four Mg $2s$ and $2p$ semicore bands correspond to Elk bands 2--5 and FDPW bands 3--6. The valence RMSE uses Elk bands 6--9 and FDPW bands 7--10 for every map.

Elk 10.7.8 \citep{elk_code} references use nonrelativistic PBE, $\texttt{rgkmax}=14$, $\texttt{gmaxvr}=50$, $\texttt{lmaxapw}=\texttt{lmaxo}=12$, $\texttt{lradstp}=1$, $\texttt{nrmtscf}=4$, $\texttt{nxlo}=3$, muffin-tin radii of $1.25$ bohr ($1.43$ bohr for silicon), and the local-orbital and automatic-linearization options. These settings give an interstitial orbital cutoff of $62.7$\,Ha, or $47.9$\,Ha in silicon, which is chosen for a reference and lies beyond what Elk needs. To find the cutoff at which Elk itself meets the energy target, we repeat the calculations on the $10^3$ mesh with a smaller orbital cutoff and all other settings unchanged, and lower the cutoff until the energy lies $50$\,meV/atom from the reference (Table~\ref{tab:basis}). Inside the spheres Elk uses numerical radial functions, one augmentation function for each $l\le12$ and $19$ or $20$ local-orbital radial functions per atom. The $1s$ shells of B, C, N and O and the $2s$ and $2p$ shells of Mg and Si are treated as valence, each with an additional local orbital at the core eigenvalue. For the auxiliary references, the per-atom energy tolerance is the largest of the Elk--FHI-aims difference, the difference between two Elk basis levels, and $1.36$\,meV/atom. Table~\ref{tab:refs} lists the reference energies and tolerances.

\begin{table*}[!tbp]\centering\small
\caption{Elk total energies (eV/cell) and tolerances (meV/atom) on the map mesh and on the $4^3$ mesh.}
\label{tab:refs}
\setlength{\tabcolsep}{5pt}
\begin{tabular}{llrrrr}\toprule
 & Map & \multicolumn{2}{c}{Map mesh} & \multicolumn{2}{c}{$4^3$ mesh}\\
\cmidrule(lr){3-4}\cmidrule(lr){5-6}
System & mesh & $E_{\rm ref}$ & Tolerance & $E_{\rm ref}$ & Tolerance\\\midrule
Diamond & $\Gamma$ & $-2042.80078$ & $5.85$ & $-2072.44984$ & $5.85$ \\
c-BN & $\Gamma$ & $-2142.61987$ & $6.94$ & $-2167.55377$ & $6.94$ \\
3C-SiC & $\Gamma$ & $-8893.74221$ & $8.84$ & $-8911.75359$ & $8.84$ \\
MgO & $\Gamma$ & $-7481.41208$ & $4.63$ & $-7492.30151$ & $4.63$ \\
Silicon & $\Gamma$ & $-15733.14724$ & $8.65$ & $-15749.90225$ & $4.90$ \\
\bottomrule\end{tabular}\end{table*}

\begin{table}[!tbp]\centering\small
\caption{Top: orbital cutoff (Ha) of each grid $N$, of the Elk reference (Ref.), and of Elk at the energy target (Target). Bottom: basis functions per k-point and band when the energy target is met, and parameters of the four-layer flow map.}
\label{tab:basis}
\setlength{\tabcolsep}{2.6pt}
\begin{tabular}{@{}lrrrrrrrrr@{}}\toprule
 & \multicolumn{7}{c}{Grid $N$} & \multicolumn{2}{c}{Elk}\\
\cmidrule(lr){2-8}\cmidrule(l){9-10}
System & $8$ & $12$ & $16$ & $20$ & $24$ & $32$ & $48$ & Ref. & Target\\\midrule
Diamond & $13.9$ & $31.3$ & $55.6$ & $86.9$ & $125$ & $222$ & $501$ & $62.7$ & $11.1$\\
c-BN & $13.5$ & $30.5$ & $54.1$ & $84.6$ & $122$ & $217$ & $487$ & $62.7$ & $11.8$\\
3C-SiC & $9.3$ & $20.9$ & $37.2$ & $58.2$ & $83.8$ & $149$ & $335$ & $62.7$ & $17.1$\\
MgO & $10.0$ & $22.5$ & $39.9$ & $62.4$ & $89.8$ & $160$ & $359$ & $62.7$ & $17.0$\\
Silicon & $6.0$ & $13.5$ & $24.0$ & $37.5$ & $54.0$ & $96.0$ & $216$ & $47.9$ & $13.5$\\
\bottomrule\end{tabular}
\par\medskip
\setlength{\tabcolsep}{4.5pt}
\begin{tabular}{@{}lrrrrrr@{}}\toprule
 & \multicolumn{3}{c}{Elk} & \multicolumn{3}{c}{FDPW}\\
\cmidrule(lr){2-4}\cmidrule(lr){5-7}
System & APW & Local & Total & $N$ & PW & Map\\\midrule
Diamond & $135$ & $392$ & $527$ & $20$ & $2891$ & $24$\\
c-BN & $155$ & $391$ & $546$ & $20$ & $2891$ & $48$\\
3C-SiC & $470$ & $394$ & $864$ & $24$ & $5029$ & $72$\\
MgO & $423$ & $394$ & $817$ & $20$ & $2891$ & $44$\\
Silicon & $638$ & $396$ & $1034$ & $32$ & $12039$ & $64$\\
\bottomrule\end{tabular}
\par\smallskip\begin{minipage}{.98\linewidth}\footnotesize
The grid $N=40$, used for silicon, has a cutoff of $150$\,Ha. For FDPW we take the smallest grid that meets the target. APW counts follow from the cutoff and the cell volume. Local denotes the local orbitals, which are nonzero only inside the muffin-tin spheres. The map parameters are shared by all bands and k-points.
\end{minipage}
\end{table}

\section{Band errors and grid size} \label{app:banderr}

\begin{figure*}[!t]
\centering
\includegraphics[width=\linewidth]{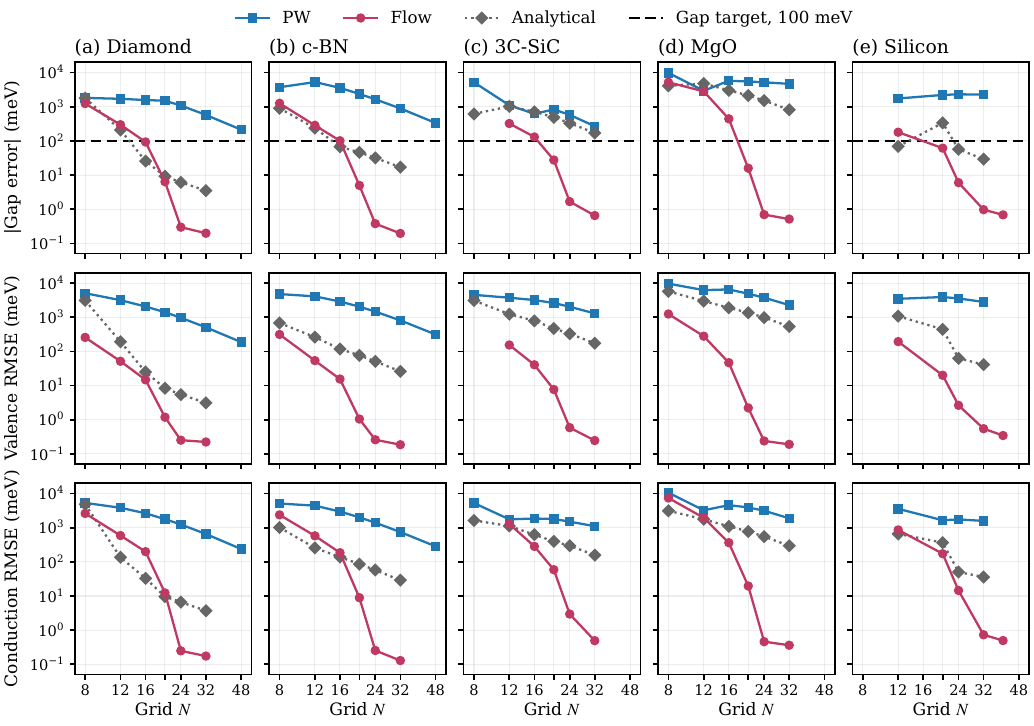}
\caption{Gap, valence and conduction errors relative to Elk on the $10^3$ mesh against the orbital grid $N$.}
\label{fig:banderr}
\end{figure*}

Figure~\ref{fig:banderr} shows the band errors of the maps and bases of Figure~\ref{fig:convergence}. The flow has the smallest valence RMSE on every grid. On the coarsest grids the analytical map can give a smaller gap or conduction error. On finer grids the flow has the smallest error in all three measures.
\begin{figure*}[!t]
\centering
\includegraphics[width=0.96\linewidth]{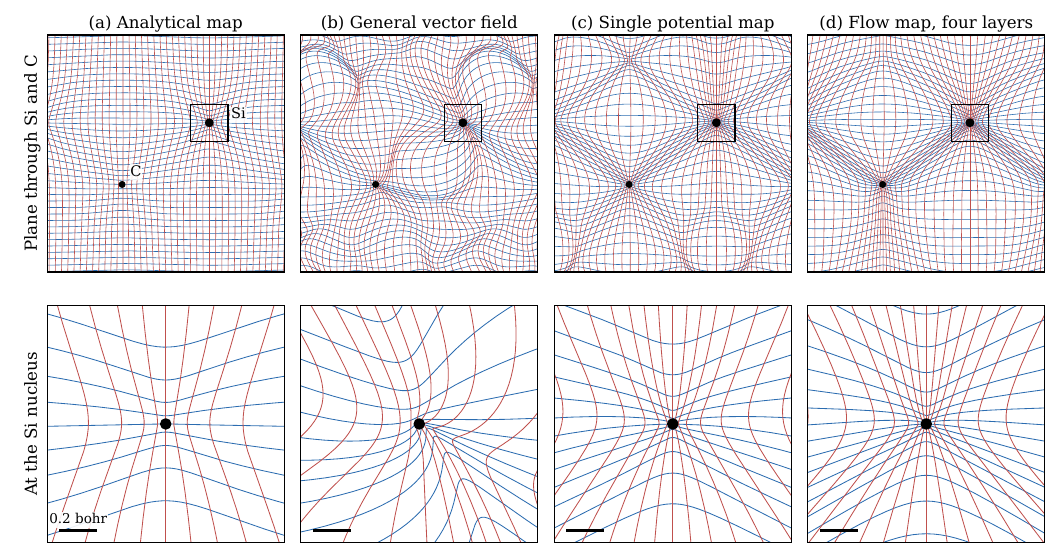}
\caption{Four coordinate maps in the Si--C mirror plane of 3C-SiC ($N=24$), with a closer view of the Si nucleus below. Panel (b) shows a projection because the general vector field displaces points by up to $0.2$\,bohr out of the plane.}
\label{fig:grids4}
\end{figure*}

\begin{figure*}[!t]
\centering
\includegraphics[width=0.96\linewidth]{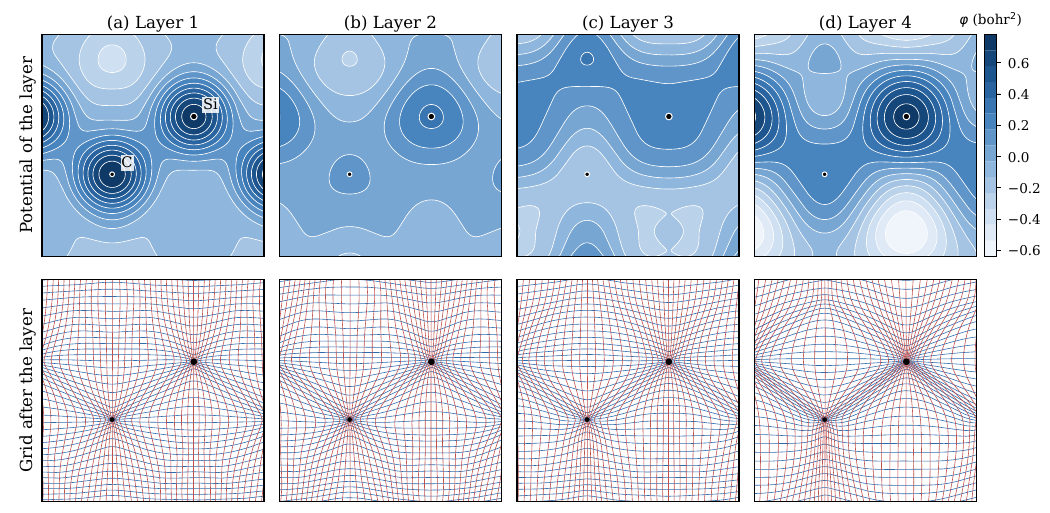}
\caption{The four layers of the flow map in Figure~\ref{fig:grids4}(d). Top: scalar potential $\varphi$ of each layer, in the coordinates that the layer receives. Bottom: a uniform grid after the first one to four layers.}
\label{fig:layers4}
\end{figure*}

Figure~\ref{fig:layers4} takes the flow map of Figure~\ref{fig:grids4}(d) apart. The first layer supplies most of the contraction at both nuclei, and the fourth adds to it at Si.

\section{Pseudopotentials} \label{app:pp}

\begin{figure*}[!t]
\centering
\includegraphics[width=.973\linewidth]{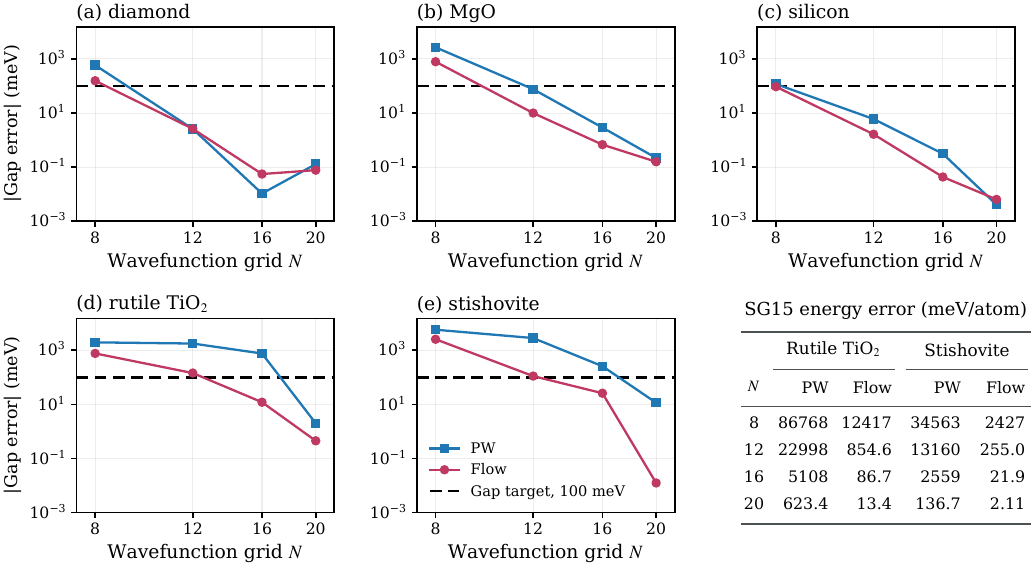}
\caption{Gap and energy errors with SG15 pseudopotentials relative to Quantum ESPRESSO.}
\label{fig:pp}
\end{figure*}

The method works with pseudopotentials without changes to the map. We use scalar-relativistic SG15 norm-conserving pseudopotentials \citep{schlipf15_optim_algor_gener_oncv_pseud,hamann13_optim_norm_conser_vander_pseud}, optimize two layers at $\Gamma$ with $\lambda_{\min}\ge 0.03$, and freeze the map on the denser mesh. Quantum ESPRESSO \citep{giannozzi09_quant_espres} supplies the references for the same pseudopotentials, cells and paths. We use the full path except for the MgO PW gap, taken at $\Gamma$ where both reference band edges lie.

The acceleration is smaller than with point nuclei. A pseudopotential removes the core states and smooths the valence orbitals near the nucleus, so it already does part of the work of the map. The remaining gain depends on the solid (Figure~\ref{fig:pp}). Plane waves converge slowly in rutile TiO$_2$ and in stishovite (SiO$_2$). There the flow meets the gap target at smaller $N$ and reduces the gap and energy errors on every grid. Both PW paths are gapless on the coarsest grid. In diamond, MgO and silicon, plane waves already converge quickly. The flow reduces the gap error on coarse grids, while either basis can give the smaller error on finer grids.

Hamann found the same contrast. Adaptive coordinates strongly accelerated the total-energy convergence of SiO$_2$ and hardly changed the coordinates in bulk silicon \citep{hamann95_adapt_curvil_coord}. They also gave accurate bands of rutile TiO$_2$ at a modest average cutoff \citep{hamann97_adapt_coord_elect_struc_bands}. Table~\ref{tab:pp-hamann} compares the flow with our implementation of his map, a symmetric vector field with a shear energy, using his published cutoffs and shear strengths: $E_c=6$\,Ha and $\mu=2.72$\,meV/bohr$^3$ in TiO$_2$, and $10$\,Ha and $1.36$\,meV/bohr$^3$ in stishovite. The flow has the smaller error on every grid in both solids, and going from two to four layers lowers it further. In TiO$_2$ the four-layer flow meets the energy target on a coarser grid than Hamann's map. In stishovite the difference on the coarsest grid is small.

\begin{table}[!htbp]\centering\small
\caption{Refined energy error at $\Gamma$ relative to Quantum ESPRESSO with SG15 pseudopotentials (meV/atom).}
\label{tab:pp-hamann}
\setlength{\tabcolsep}{5pt}
\begin{tabular}{@{}lrrrrrr@{}}\toprule
 & \multicolumn{3}{c}{TiO$_2$} & \multicolumn{3}{c}{Stishovite}\\
\cmidrule(lr){2-4}\cmidrule(lr){5-7}
$N$ & $12$ & $16$ & $20$ & $12$ & $16$ & $20$\\\midrule
Hamann's map & $1455.8$ & $122.7$ & $14.0$ & $183.1$ & $21.3$ & $4.7$\\
Flow, two layers & $639.7$ & $59.0$ & $9.5$ & $169.3$ & $13.3$ & $1.4$\\
Flow, four layers & $512.9$ & $40.9$ & $3.3$ & $144.5$ & $7.6$ & $0.8$\\
\bottomrule\end{tabular}
\end{table}

For the SG15 reference gaps of diamond, MgO and silicon, Quantum ESPRESSO 7.4 uses PBE, a plane-wave cutoff of $60$\,Ha and a $\Gamma$-centered $10^3$ density mesh. We evaluate the reference bands on the same 79-point path as the flow bands.

For the two rutile structures ($P4_2/mnm$), we place the cation at the origin and oxygen at fractional coordinates $(u,u,0)$. For TiO$_2$ we use $a=4.594$\,\AA{} and $c=2.959$\,\AA{} \citep{abrahams71_rutile} with $u=0.3053$ \citep{hamann97_adapt_coord_elect_struc_bands}. For stishovite we use $a=4.1773$\,\AA{} and $c=2.6655$\,\AA{} \citep{hill83_stishovite} with $u=0.3062$ \citep{ross90_stishovite}. Quantum ESPRESSO uses the same six-atom cells, SG15 files and $\Gamma$-centered $4\times4\times6$ mesh as FDPW. The wavefunction cutoff is $140$\,Ha for both band structures and the stishovite total energy, and $160$\,Ha for the TiO$_2$ total energy. The density cutoff is four times the wavefunction cutoff. We sample the same tetragonal path in both codes, with 93 points for TiO$_2$ and 107 for stishovite.

\section{Wall time} \label{app:time}

For a fair comparison we run all methods in our own implementation, with the same eigensolver, SCF scheme and convergence thresholds, on one GPU of an NVIDIA GB200 system with $35$ processor cores. We measure the time from the start of the program to the converged SCF on the $10^3$ mesh. This includes start-up and compilation and, for the flow, the optimization of the map at $\Gamma$. We also repeat each calculation in the same process to show the time of the computation alone. Table~\ref{tab:time} gives the medians of five runs and of three repetitions, the peak memory allocated on the GPU, and the energy error.

The timed runs use looser thresholds than the other calculations. The SCF ends when the energy changes by less than $2.7\times10^{-5}$\,eV and the density residual is below $10^{-4}$. The fit to free atoms ends when ten steps lower $S$ by less than $50$\,meV/atom. In the crystal, the map optimization ends when three steps lower the energy by less than $10$\,meV/atom. The energy errors therefore differ from those in Table~\ref{tab:limit}. For plane waves we use that the kinetic energy and the Poisson equation are diagonal in reciprocal space. None of the methods is fully optimized, and all of these times can still decrease.

\begin{table*}[!tb]\centering\small
\caption{Wall time, peak GPU memory and energy error on the $10^3$ mesh. The whole run includes start-up and compilation.}
\label{tab:time}
\setlength{\tabcolsep}{2.2pt}
\begin{tabular*}{\linewidth}{@{\extracolsep{\fill}}llrrrrrrrrr@{}}\toprule
 & & & \multicolumn{3}{c}{Whole run (s)} & \multicolumn{3}{c}{Computation alone (s)} & Memory & Error\\
\cmidrule(lr){4-6}\cmidrule(lr){7-9}
System & Basis & $N$ & Map at $\Gamma$ & $10^3$ run & Total & Map at $\Gamma$ & $10^3$ run & Total & (GB) & (meV/atom)\\\midrule
Diamond & PW & $48$ & -- & $1.78$ & $1.78$ & -- & $0.24$ & $0.24$ & $5.4$ & $15530$\\
 & PW, ANC & $48$ & -- & $1.72$ & $1.72$ & -- & $0.24$ & $0.24$ & $5.4$ & $6423$\\
 & Analytical & $32$ & -- & $2.11$ & $2.11$ & -- & $0.17$ & $0.17$ & $3.2$ & $239$\\
 & Flow & $20$ & $1.81$ & $0.27$ & $2.08$ & $0.17$ & $0.08$ & $0.25$ & $1.6$ & $9.5$\\
 & Elk, target$^{a}$ & -- & -- & -- & $69.4$ & -- & -- & -- & -- & $49.9$\\
 & Elk, ref.$^{a}$ & -- & -- & -- & $604$ & -- & -- & -- & -- & --\\\midrule
c-BN & PW & $48$ & -- & $1.81$ & $1.81$ & -- & $0.31$ & $0.31$ & $5.4$ & $19859$\\
 & PW, ANC & $48$ & -- & $1.76$ & $1.76$ & -- & $0.29$ & $0.29$ & $5.4$ & $10602$\\
 & Analytical & $32$ & -- & $2.11$ & $2.11$ & -- & $0.23$ & $0.23$ & $3.2$ & $2404$\\
 & Flow & $20$ & $1.83$ & $0.25$ & $2.08$ & $0.29$ & $0.08$ & $0.37$ & $1.6$ & $26.2$\\
 & Elk, target$^{a}$ & -- & -- & -- & $57.3$ & -- & -- & -- & -- & $49.2$\\
 & Elk, ref.$^{a}$ & -- & -- & -- & $1914$ & -- & -- & -- & -- & --\\\midrule
3C-SiC & PW & $48$ & -- & $2.00$ & $2.00$ & -- & $0.51$ & $0.51$ & $6.9$ & $462800$\\
 & PW, ANC & $48$ & -- & $2.05$ & $2.05$ & -- & $0.52$ & $0.52$ & $6.9$ & $450022$\\
 & Analytical & $32$ & -- & $2.21$ & $2.21$ & -- & $0.35$ & $0.35$ & $3.3$ & $22089$\\
 & Flow & $24$ & $2.20$ & $0.60$ & $2.80$ & $0.66$ & $0.50$ & $1.16$ & $2.5$ & $16.4$\\
 & Elk, target$^{a}$ & -- & -- & -- & $146.9$ & -- & -- & -- & -- & $49.4$\\
 & Elk, ref.$^{a}$ & -- & -- & -- & $5627$ & -- & -- & -- & -- & --\\\midrule
MgO & PW & $48$ & -- & $2.03$ & $2.03$ & -- & $0.51$ & $0.51$ & $6.9$ & $275912$\\
 & PW, ANC & $48$ & -- & $2.03$ & $2.03$ & -- & $0.52$ & $0.52$ & $6.8$ & $259220$\\
 & Analytical & $32$ & -- & $2.28$ & $2.28$ & -- & $0.35$ & $0.35$ & $3.3$ & $58677$\\
 & Flow & $20$ & $2.20$ & $0.29$ & $2.49$ & $0.57$ & $0.23$ & $0.80$ & $1.7$ & $38.3$\\
 & Elk, target$^{a}$ & -- & -- & -- & $147.9$ & -- & -- & -- & -- & $49.5$\\
 & Elk, ref.$^{a}$ & -- & -- & -- & $2115$ & -- & -- & -- & -- & --\\\midrule
Silicon & PW & $48$ & -- & $2.05$ & $2.05$ & -- & $0.58$ & $0.58$ & $9.0$ & $1258643$\\
 & PW, ANC & $48$ & -- & $2.08$ & $2.08$ & -- & $0.58$ & $0.58$ & $9.0$ & $1249980$\\
 & Analytical & $32$ & -- & $2.41$ & $2.41$ & -- & $0.41$ & $0.41$ & $4.5$ & $27359$\\
 & Flow & $32$ & $2.45$ & $1.06$ & $3.51$ & $0.90$ & $0.99$ & $1.89$ & $4.6$ & $30.4$\\
 & Elk, target$^{a}$ & -- & -- & -- & $124.7$ & -- & -- & -- & -- & $49.3$\\
 & Elk, ref.$^{a}$ & -- & -- & -- & $6111$ & -- & -- & -- & -- & --\\
\bottomrule\end{tabular*}
\par\smallskip\begin{minipage}{.98\linewidth}\footnotesize
$^{a}$Elk uses eight cores of an Intel Xeon Silver 4314 CPU. We report the time at the first tested cutoff that meets the energy target and at the reference cutoff. These CPU times are for context and cannot be compared directly with the GPU times.
\end{minipage}
\end{table*}
\makeatletter
\if@twocolumn\setlength{\@dblfptop}{0pt}\fi
\makeatother

\begin{figure*}[!tbp]
\centering
\includegraphics[width=\linewidth]{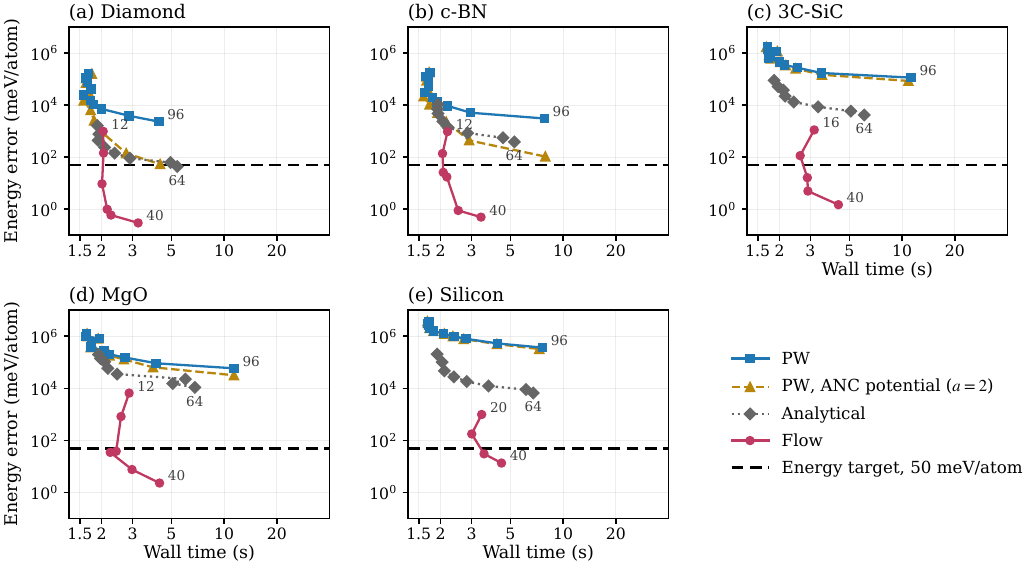}
\caption{Energy error against wall time on the $10^3$ mesh. Each point shows the median time of three runs including start-up and compilation. Labels give the grid size $N$.}
\label{fig:time-error}
\end{figure*}

In the time the flow needs to reach the energy target, no baseline reaches it in any of the five solids on the grids tested (Figure~\ref{fig:time-error}).

\end{document}